\documentclass[twocolumn,twocolappendix]{aastex701}
\usepackage{amsmath}
\usepackage{color}           

\graphicspath{{./fig/}{./png/}}

\def\bl{Babcock--Leighton}
\newcommand{\Fig}[1]{Figure~\ref{#1}}

\newcommand{\Tab}[1]{Table~\ref{#1}}
\newcommand{\Tabss}[2]{Tables~\ref{#1}--\ref{#2}}
\newcommand{\Eq}[1]{Equation~(\ref{#1})}
\newcommand{\App}[1]{Appendix~\ref{#1}}

\shorttitle{Early Prediction of Solar Cycle 26}
\shortauthors{Gupta et al.}

\begin{document}

\title{Similar Decay Rates of the Solar Cycles Allow Prediction of the Amplitude of a Cycle Well Before its Onset: A Forecast of Solar Cycle 26 Using Physics-Based Models}

\author[0009-0003-7500-7258]{Rambahadur Gupta}
\affiliation{Department of Physics, Indian Institute of Technology (Banaras Hindu University), Varanasi 221005, India}
\email{rambahadurgupta.rs.phy23@itbhu.ac.in} 

\author[0009-0003-9620-1623]{Soumya Mishra}  
\affiliation{National Institute of Science Education and Research, Bhubaneswar, Odisha 752050, India}
\affiliation{Homi Bhabha National Institute, Training School Complex, Anushakti Nagar, Mumbai 400094, India}
\email{soumya.mishra2023@niser.ac.in} 

\author[0000-0002-8883-3562]{Bidya Binay Karak}
\affiliation{Department of Physics, Indian Institute of Technology (Banaras Hindu University), Varanasi 221005, India}
\email[show]{karak.phy@iitbhu.ac.in}

\begin{abstract} 
Forecasting the amplitude of a sunspot cycle well before its onset is essential for anticipating long-term space weather conditions. But the most reliable physical precursor, the axial dipole moment (DM) at solar minimum, becomes available only when the cycle ends. Existing early forecasts assume a constant DM late in the cycle or add synthetic active regions for its unobserved remainder.  
Here we ask at what phase of the cycle the amplitude of the next cycle is largely determined. 
We compute the contribution of observed sunspot groups for Cycles 15--25 to the DM using three Babcock--Leighton-type models of widely different complexity: a 1D surface flux transport model and an algebraic model, both using the properties of individual active regions, and an empirical model using cycle-averaged area, tilt, and latitude. 
In all three, the DM from active regions emerging between solar minimum and one year after the rising-to-declining transition ($T_T$) correlates strongly with the next cycle amplitude ($r \approx 0.9$). Active regions emerging in the later phase of the solar cycle (after $T_T + 1$ years) still add to the DM, but nearly equally in every cycle, because all cycles decline at the same rate. 
A cycle can thus be forecast once it unambiguously enters its declining phase, i.e., about 10~years before the target peak. Hindcasts for Cycles 16–25 agree with predictions from the observed DM. Using active regions through October 2025, we forecast a peak sunspot number of $139 \pm 27$ for Cycle~26, moderately weaker than or nearly comparable to Cycle 25.

\end{abstract}


\section{Introduction} \label{sec:intro}

The solar cycle, commonly characterized using the Sun's magnetic field and proxies such as the sunspot number, exhibits considerable variability.
There have been periods of unusually high activity, including the Modern Grand Maximum near Cycle~19 \citep{sol04}, and extended low-activity episodes such as the Maunder Minimum \citep{Eddy}.
This irregular variability poses a challenge for predicting the amplitude of a cycle before its onset. However, predicting the solar cycle is important because the occurrence rates of solar flares and coronal mass ejections closely follow the solar cycle \citep{Chen11, Scott15}.
These eruptions are primary drivers of space weather and contribute to substantial decadal variations in the near-Earth space environment \citep{Clark06, Schrijver15, Temmer21, Cliver22, GEORGOULIS2024}. Predictions also provide a means of assessing the predictive capability of theoretical models of the solar cycle \citep{Dikpati2006, Charbonneau2020, Kar23}.

A wide range of methods has been applied to forecast the amplitude of the last few cycles before their onset or near the preceding minimum \citep{Pesnell12, Petrovay20, Bhowmik23, Miesch25, Kar26}, with mostly disappointing results. The mean forecast underestimated the observed amplitude of Cycle 25 but overestimated that of Cycle 24 \citep{Kar26}.
Polar field-based predictions \citep{Sch78, Schatten2005, Svalgaard2005, Pishkalo2010, Pesnell2018, Svalgaard20, Janssens21, Kumar21} that exploit the observed linear relation between the polar field and the strength of the next cycle have shown good predictive skill \citep{WS09, Muno13, Priy14, mishra25}. Similarly dynamo models that assimilate the observed polar field at solar minimum \citep{JCC07, Guo21} have shown good predictive skill.
This predictive capability arises because the polar field is sheared by a steady differential rotation to generate a toroidal field, which eventually gives rise to active regions for the next cycle \citep{Sch78, CCJ07, CB11, YNM08, CS15}.

The Sun's large-scale poloidal field, observed near the poles as the polar field, is generated through the decay and dispersal of tilted active regions, the so-called \bl\ process \citep{Ba61, Le64}. A related quantity, the axial dipole moment (DM), often serves as an even better precursor of the solar cycle than the polar field \citep{CS07, Jiang2018, Kumar21, Pal26}. Models such as surface flux transport \citep[SFT;][]{Le64, DeVore84, Wang1989, Sheeley05, yeates23} compute the
DM at the end of a cycle from the observed active regions. But because every active region of the cycle enters into this computation, the next cycle can therefore be predicted only when the observations of all the active regions in the current cycle become available, i.e., near its end.

The real challenge, however, is to predict the next cycle while the
present one is still in progress, well before solar minimum, the
conventional benchmark for solar cycle prediction \citep{Sch78}.
Two main approaches have been developed.
In the first, SFT models were driven with the observed active regions of the ongoing cycle,
supplemented by synthetic ones for its remaining part, to estimate the
DM ahead of the minimum; forecasts of Cycle 25 were made in this way
\citep{Cameron2016, HU16, Jiang2018, BN18, UH18}. The second approach
exploits the fact that the DM changes little over the last few years of
a cycle \citep{Iijima17}, so the polar field measured 2--3
years before the minimum already carries the signature of the next
cycle \citep{Kumar21}. Its growth rate over the three years following the polar field reversal was later shown to be an even better precursor
\citep{Kumar22, BKK23}.
The Cycle 25 predictions from these approaches were broadly similar, yet none matched the observed peak closely, and forecasting the cycle amplitude well before the minimum remains difficult.

Here, we ask a more fundamental question: at what phase of the solar cycle is the amplitude of the following cycle largely determined? We address this question using three complementary models rooted in the observationally-supported \bl\ process. We demonstrate that active regions emerging during the rising and peak phases carry most of the predictive information about the strength of the following cycle. During the remaining declining phase, when solar cycles decay at nearly the same rate \citep{W55, Hat11, CS16, BKC22}, the DM also evolves at a broadly similar rate from cycle to cycle. Consequently, this phase contributes relatively little to the cycle-to-cycle variation that determines the amplitude of the following cycle. This result enables a physics-based prediction of the amplitude of Solar Cycle 26 more than a decade before its onset.

To determine when the DM becomes predictive of the following cycle, we compute its evolution using data-assimilated models (see Sections~\ref{sec:data}--\ref{sec:models}). We employ three complementary models---1D SFT, algebraic, and empirical---that are rooted in the same \bl\ process but differ substantially in technical complexity. We compute DM using the observed active regions in these models across different phases of the solar cycle over the past 11 cycles, starting with Cycle 15.

\section{Data} \label{sec:data}

To estimate the DM or polar field produced at the end of each cycle, we need information about active regions. For this, we use individual sunspot groups from the Royal Greenwich Observatory (RGO) and SOON (USAF/NOAA) datasets, which provide group area, heliographic latitude, and longitude \citep{hathaway_ARdata}. We multiply a scaling factor of 1.4 to sunspot groups area with the area value $<206~\mu$Hem (millionths of a solar hemisphere) from SOON to make the data consistent with RGO \citep{BN18}.

To determine the tilt angle of sunspot groups, we combined multiple datasets chronologically according to their respective observation periods by concatenating the data covering different observational periods, namely, the Kodaikanal
(KK) dataset for 1905--1917, the Mount Wilson Observatory (MWO) dataset for 1917--1974, the Debrecen Photoheliographic Data (DPD) for 1974--2014,
and ARISE \citep{Wang23, Wang24} for 2014--2025. Thus, the combined dataset provides a continuous time series of tilt-angle measurements from 1905 to 2025. We then used this dataset to calculate the tilt coefficient for each solar cycle, starting from Cycle 15.

To separate the individual cycles based on the monthly smooth (13 month) International Sunspot Number (ISSN V2.0) data, we first identify the time of minimum ($T_0$), and then the duration from one $T_0$ to the next $T_0$ is taken as a cycle length. In addition, the rising phase is defined as the window from $T_0$ to $T_T$, where $T_T$ is the time of the peak of the cycle measured from the monthly smooth sunspot number. However, some cycles do not display a single unambiguous peak even in the 13 month smoothed sunspot number data; rather, there is a second peak near the time of maximum \citep{KMB18}. To undoubtedly identify the declining phase, we consider the second peak as the transition time $T_T$ so that in our rising phase, the complete active phase is captured. The $T_T$ considered for each cycle is marked in a figure of \App{app:trans}.

To get an estimate of the polar magnetic field, we employ the measurements from the Wilcox Solar Observatory (WSO), which is available from 1976.
However, for the past cycles for which we do not have direct measurements of polar field, we rely on a proxy: $A(t)$ index \citep{Makarov01} which was produced by taking the sum of the intensities of the dipole and octupole components of the reconstructed magnetic field from H$\alpha$ synoptic charts from 1915 to 1999.
Using these two data sets (WSO polar field and $A(t)$ index) and with an appropriate scaling of 0.1091 to the WSO polar field, measured in unit of $\mu\mathrm{T}$, we generate homogeneous data for the polar field strength during Cycles 15--25.

\begin{figure*}
  \centering
  \includegraphics[width=\textwidth]{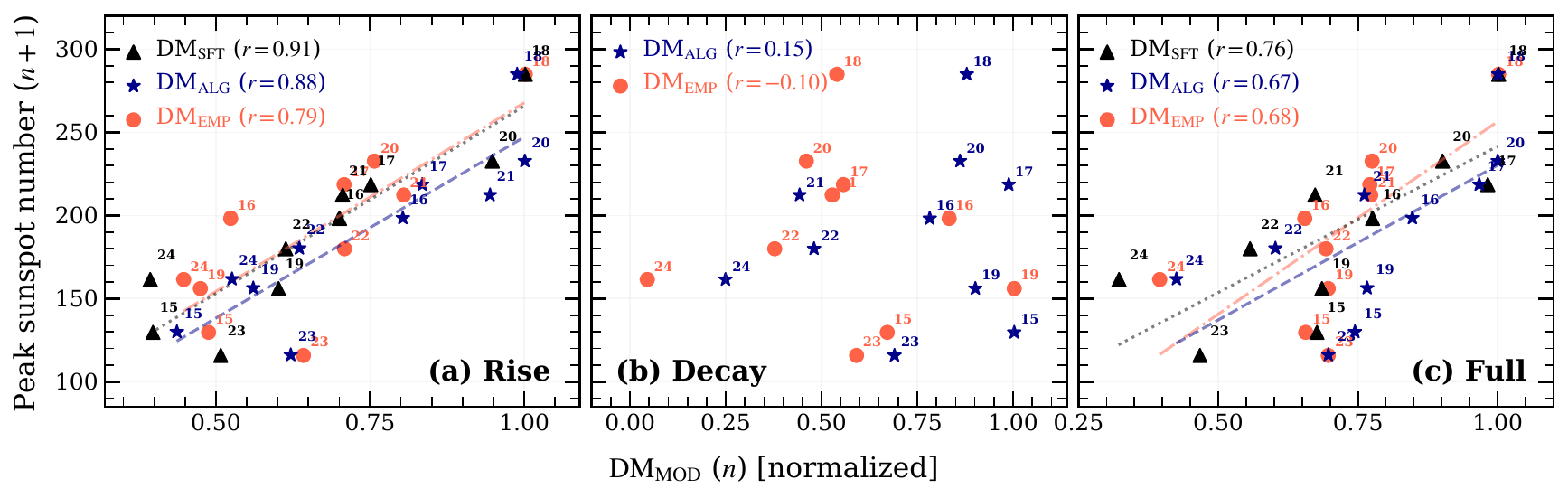}
  \caption{Scatter plots between the DM computed using SFT (black triangle), algebraic (blue asterisk), and empirical (red circles) models and the amplitude of the next sunspot cycle. (a), (b) and (c) respectively are for rising, decaying, and full cycle phases. The corresponding linear (Pearson) correlation coefficients ($r$) are printed on each subplot.}
  \label{fig:polcorr}
\end{figure*}

\section{Models} \label{sec:models}

We estimate the contribution of the active regions to the DM through three different models.

\subsection{SFT Model} \label{app:sft}

First, we employ a 1D SFT model \citep{Petrovay+Talafha, Jithu24} that solves the following equation for the radial magnetic field on the solar surface:
\begin{equation}
\begin{split}
\frac{\partial B_r(\lambda,t)}{\partial t}
=&
-\frac{1}{R_\odot \cos\lambda}
\frac{\partial}{\partial \lambda}
\left[
v(\lambda)\,B_r(\lambda,t)\,\cos\lambda
\right] \\
&+
\frac{\eta}{R_\odot^{2}\cos\lambda}
\frac{\partial}{\partial \lambda}
\left[
\cos\lambda
\frac{\partial B_r(\lambda,t)}{\partial \lambda}
\right]\\
&
-\frac{B_r(\lambda,t)}{\tau}
+S(\lambda,t),
\end{split}
\label{eq:sft}
\end{equation}
where $\lambda$ is the solar latitude and  $R_\odot$ is the radius.
We take the turbulent diffusivity $\eta = 250\ \mathrm{km^2\,s^{-1}}$, and $u_0 = 15\ \mathrm{m\,s^{-1}}$, with the meridional flow following the dead-zone profile
\begin{equation}
v(\lambda) =
\begin{cases}
u_0 \sin(\pi \lambda/\lambda_0), & |\lambda| < \lambda_0 \\
0, & |\lambda| \ge \lambda_0,
\end{cases}
\label{eq:flow}
\end{equation}
where $\lambda_0 = 75^\circ$.
Although different SFT models used different values of $\tau$ in their models to reduce spurious cycle-to-cycle memory in the polar field \citep{Baumann2006, CS07, yeates23}, we take $\tau = 5$~yr as used in \citet{BN18}; however, see  \App{app:robust} for more on this.
Now for the source $S(\lambda,t)$ in \Eq{eq:sft}, we inject active regions following the same procedure as given in \citet{BN18}.

Finally, we compute the axial DM from the following formula:
\begin{equation}
{\rm DM}(t) = \frac{3}{2} \int_{-\pi/2}^{\pi/2} B_r(\lambda,t)\, \cos\lambda\, \sin\lambda\, \mathrm d \lambda.
\label{eq:dipole}
\end{equation}

In our study, we perform SFT simulations starting from Cycle 15. However, we need an initial magnetic field, which is not available from any observation. Therefore, to minimize the effect of the initial field on our results, we start simulating from Cycle 12, when active region data are available, and consider the axial dipole moment DM$_{\rm SFT}$ from Cycles 15 to 25. The computed DM$_{\rm SFT}$ shows good agreement with the observed DM/proxy during this period; the correlation coefficient is 0.70 $(p = 0.001)$ for the entire yearly binned dataset and 0.65 ($p=0.004$) for the peaks. For the cycles 21 to 25 observed and model polar field  peak to peak correlation coefficient is 0.94.

\subsection{Algebraic Model} \label{app:alg}

In the second, we make an algebraic quantification of the contributions of active regions that captures the essence of longitudinally averaged SFT simulation to find an approximate DM at the end of a cycle \citep{Jiang19, Pet20, Nagy20, pal2024}.
Using the observed properties of active regions, we compute the sum of the contributions of all active regions to the Sun's large-scale axial dipole instead of solving the SFT equation numerically.

The initial unsigned DM produced by an individual sunspot group can be computed from
\begin{equation}
\delta D_{1,i}
=
\frac{3}{4\pi R_{\odot}^{2}}
\Phi_i d_{\lambda,i}\cos\lambda_i,
\label{eq:dD1}
\end{equation}
where $\Phi_i$, $d_{\lambda,i}$, and $\lambda_i$ are the magnetic flux, latitudinal separation between the leading and following polarities, and latitudinal position of the $i^{\rm th}$ group, respectively.

If this active region emerges at time $t_i$, then the ultimate contribution to the DM at the end of the cycle can be given by
\begin{equation}
\delta D_{U,i}
= C\exp\!\left(
-\frac{\lambda^{2}}
{2\lambda_{R}^{2}}
\right) \delta D_{1,i}\,
\exp\!\left(\frac{t_i-t_{n+1}}{\tau}\right),
\label{eq:DMu}
\end{equation}
where
\begin{equation}
\lambda_R =
\left(
\sigma^2 +
\frac{\eta}
     {R_\odot^2 \, \Delta_v}
\right)^{1/2},
\qquad
\Delta_v =
\left(
\frac{1}{R_\odot}
\frac{dv}{d\lambda}
\right)_{\lambda=0}.\nonumber
\end{equation}
Here $\lambda_R$ represent the dynamo effectivity range which is define for the low-latitude limit \citep{Pet20}, can be taken as constant which are calculated by the values of turbulent diffusion and meridional circulation. According to our model parameter $\lambda_R = 6.3^\circ$ and the parameter $C = 5.48$,  $\Delta_v$ represent the latitudinal gradient of the meridional flow at the equator,  $\sigma = 0.56^\circ$ is the half-width of the sunspot (Gaussian), and values of $\eta$ and $v$ are the same as those used in the SFT model. To be consistent with previous algebraic models, we take $\tau = \infty$; however, we have checked our results at different values of $\tau$ (\App{app:robust}), including at $\tau=5$ years as used in our SFT model. Finally, the net contribution of all active regions DM$_{\rm ALG}$ is calculated by adding $\delta D_{U,i}$ over all active regions.

\subsection{Empirical Model} \label{app:emp}

Finally, we make even the simplest empirical model to estimate the contribution of the active regions to the polar field using an appropriate combination of active region properties and prior knowledge of SFT modelings. As flux from active regions decays and disperses to generate the polar flux, the polar field at the end of a cycle should naturally be positively correlated with the total sunspot flux.
Furthermore, a strong (weak) cycle produces sunspots at higher (lower) latitudes \citep{W55, SWS08, MKB17}, which are less effective in generating polar field \citep{JCS14, KKS24}. Finally, the tilt of the active regions is crucial for the polar field generation and is cycle dependent; the average tilt is anti-correlated with the cycle strength \citep{Das10, Das13, Jha20, Jiao21, Sreedevi24}. Inspired by these facts, \citet{Dey25} showed that the total area ($A_{\rm tot}$) times the average tilt divided by the average latitude ($\langle|\lambda|\rangle$) of sunspot groups strongly determines the amplitude of the polar field generated at the end of the cycle. Because the tilt angle has a wide distribution around its small mean, we take the slope of Joy's law as a measure of the mean tilt of active regions. For this, we fit the tilt angle data using Joy's law form, tilt: $\gamma = \gamma_0|\lambda|$ \citep{Jiao21, qin25}
and take $\gamma_0$ as a measure of the tilt. Past studies also show that this is a better measure of the strength of the tilt angle in a cycle \citep{Jha20, Jiao21}. Hence, our empirical model for the contributions of active regions to the dipole moment (in arbitrary units) is: ${\rm DM}_{\rm EMP} = A_{\rm tot} \gamma_0 / \langle|\lambda|\rangle$.

\section{Results} \label{sec:results}

\subsection{Correlations of the Dipole Moment in Different Windows} \label{sec:corr}

The contributions of the active regions to the DM computed using all three models separately for the rising phase, the declining phase, and the full cycles are shown in \Fig{fig:polcorr}. We note that for the SFT case, we first perform \textit{the full cycle simulation} shown in \Fig{fig:polcorr}(c). Then, for the partial-cycle (say, for the rising phase) simulations, the initial condition for a cycle $n$ is taken from the output of \textit{the full $(n-1)$-cycle simulation}. Furthermore, for obvious reasons, we do not conduct SFT simulations for the declining phase alone. In \Fig{fig:polcorr}(a), the window for the rising phase is taken as the time starting from $T_0$ to $T_T+1$ (where $T_0$ is the time of solar minimum and $T_T$ is the transition time, separating the rising and declining phases). As is evident from \Fig{fig:polcorr}(a), DM (active region contributors) computed in each model in the rising phase itself strongly determines the amplitude of the next sunspot cycle.
The DM in the declining phase displays no correlation (\Fig{fig:polcorr}(b)). When the declining phase is added to the rising phase, i.e., we consider the full cycle (\Fig{fig:polcorr}(c)), the correlation does not improve or even slightly weakens from its value obtained in the rising phase alone.

\begin{figure}
  \centering
  \includegraphics[width=\columnwidth]{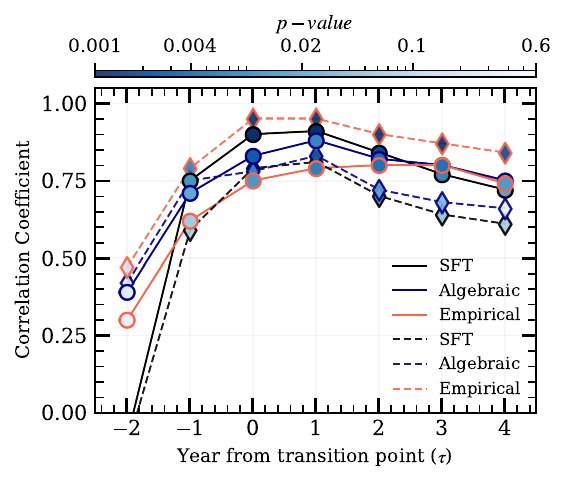}
  \caption{Variation of Pearson correlation coefficients between various contributions of the active regions (DM$_{\rm MOD}$) at different window sizes ($T_0$ to $T_T + \tau$ in years) with the amplitude of the next sunspot cycle (filled circles connecting solid lines) and DM at the end of the same cycle (diamond points connecting dashed lines). Note, $\tau = 0$ on the horizontal axis implies the active regions during $T_0$ to $T_T$, i.e., the rising phase contributes to DM. Black, blue, and red points correspond to contributions computed from SFT (DM$_{\rm SFT}$), algebraic (DM$_{\rm ALG}$), and empirical (DM$_{\rm EMP}$) models, respectively.}
  \label{fig:lag}
\end{figure}

In \Fig{fig:lag} (filled circles connected by solid lines), we demonstrate how the correlation coefficient in each model changes on shifting the window for the active region. At the smallest window size considered, i.e., $T_0 \to T_T-2$ years, correlation coefficients are minimum because fewer active regions are covered in this window and DM generated out of those active regions is mostly spent to cancel the previous cycle's DM. Active regions in the short window of the rising phase contribute negligibly to the next cycle.
Increasing the window size, i.e., covering more and more of the active phase of the cycle, increases the correlation. After about a year of the solar cycle peak ($T_T$), a further increase in the window size does not strengthen the correlation. This suggests that the active regions only during the rising and near-maximum phases strongly determine the strength of the next cycle. Contributions of active regions (DM) computed using all three methods show remarkably similar trends. The correlation coefficients and their confidence levels computed in each method are listed in \Tab{tab:lagSSN} in \App{app:corr}. The correlation values from the empirical model are systematically lower than those of the other models, which is not surprising given its crude nature.
We also checked the robustness of all these correlations in different datasets and model parameters (\App{app:robust}).
The fact that the DM produced from the active regions up to $T_T+1$ years strongly determines the amplitude of the next cycle will be exploited to make an early prediction of Cycle 26.

Instead of the amplitude of the next sunspot cycle, when we compute these correlations with the observed DM proxy at the end of the same cycle, we get a similar conclusion (diamonds connected with dashed lines in \Fig{fig:lag} and \Tab{tab:lagDM} of \App{app:corr}).
The correlation values are slightly lower in this case, possibly because we are using a DM proxy rather than the actual measured one, which has been available only since 1976.

So far, in our SFT and algebraic models, we have calculated the tilt angle of active regions assuming Joy's law.
However, observations show considerable scatter around it, and about 5\%--8\% of active regions are anti-Hale \citep{sk12, McClintock+Norton+Li14, JCS14, Munoz2021, sreedevi25}, which can cause variation in the solar cycle \citep{JCS14, Nagy17, LC17, KM17, KM18}. When we capture these facts, the correlation values remain statistically unchanged, and our general conclusion remains consistently the same; see \Tab{tab:lagSSN_AH} for the correlation values from these analyses.

\begin{deluxetable}{lcccc}
\tabletypesize{\footnotesize}
\tablecaption{Linear (Pearson) Correlation Coefficients (and $p$ Values in Parentheses) between the Modeled DM at Different Window Sizes (in Years) and the Observed Amplitude of the Next Sunspot Cycle from All Three Models, Here Simulations Are Repeated by Adding Gaussian Scatter around the Joy's Law Tilt with Zero Mean and $\sigma = -11^\circ \log{A_{U}} + 35^\circ$ \citep{JCS14}, and by Making 5\% or 8\% of Active Regions Anti-Hale (AH). Here, $A_{U}$ Denotes the Umbra Area of the Sunspot Group in $\mu$Hem.
 \label{tab:lagSSN_AH}}
\tablehead{
\colhead{} & \multicolumn{2}{c}{SFT} & \multicolumn{2}{c}{Algebraic} \\
\cline{2-3} \cline{4-5}
\colhead{Cycle Window} & \colhead{5\% AH} & \colhead{8\% AH} & \colhead{5\% AH} & \colhead{8\% AH}
}
\startdata
$T_0 \to T_T-2$ & $-$0.08 (0.831) & $-$0.08 (0.830) & 0.39 (0.262) & 0.39 (0.271) \\
$T_0 \to T_T-1$ & 0.74 (0.139) & 0.75 (0.012) & 0.72 (0.018) & 0.71 (0.020) \\
$T_0 \to T_T$   & 0.90 (0.001) & 0.90 (0.001) & 0.83 (0.003) & 0.83 (0.003) \\
$T_0 \to T_T+1$ & {\bf 0.91} (0.000) & {\bf 0.91} (0.000) & {\bf 0.89} (0.001) & {\bf 0.88} (0.001) \\
$T_0 \to T_T+2$ & 0.84 (0.002) & 0.84 (0.002) & 0.84 (0.002) & 0.82 (0.004) \\
$T_0 \to T_T+3$ & 0.77 (0.009) & 0.77 (0.008) & 0.81 (0.004) & 0.80 (0.006) \\
$T_0 \to T_T+4$ & 0.72 (0.020) & 0.72 (0.017) & 0.77 (0.009) & 0.75 (0.012)
\enddata
\end{deluxetable}

\begin{deluxetable}{lcc}
\tablecaption{Linear (Pearson) Correlation Coefficients (and $p$ Values in Parentheses) between the Modeled DM and the Observed Amplitude of the Next Sunspot Cycle at Different Window Sizes (in Years) in Algebraic and Empirical Models. \label{tab:backward}}
\tablehead{
\colhead{Cycle Window} & \colhead{Algebraic} & \colhead{Empirical}
}
\startdata
$T_0 \to T_T+1$   & 0.86 (0.002) & 0.79 (0.006) \\
$T_T-4 \to T_T+1$ & 0.88 (0.001) & 0.80 (0.005) \\
$T_T-3 \to T_T+1$ & 0.89 (0.001) & 0.85 (0.002) \\
$T_T-2 \to T_T+1$ & \textbf{0.91} (0.000) & \textbf{0.86} (0.002) \\
$T_T-1 \to T_T+1$ & 0.88 (0.001) & 0.81 (0.004) \\
$T_T \to T_T+1$   & 0.79 (0.006) & 0.51 (0.131)
\enddata
\end{deluxetable}

\begin{figure}
  \centering
  \includegraphics[width=\columnwidth]{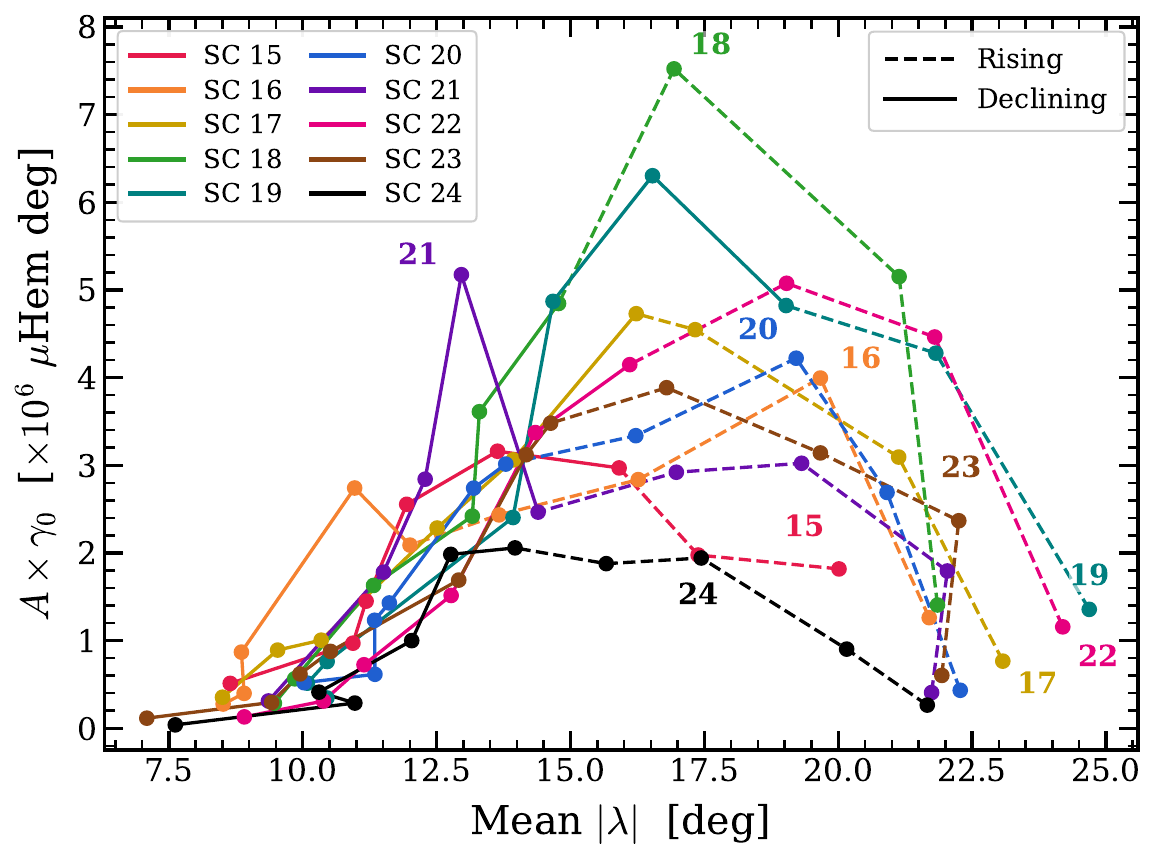}
  \caption{Yearly variation of the product of the area $A$ and the mean tilt $\gamma_0$ vs.\ the mean latitude $\langle|\lambda|\rangle$ for different cycles (here $\gamma_0$ is the phase-averaged Joy's-law coefficient, with the rising and declining phases treated separately to suppress per-year scatter). Tracks pivot at the transition point $T_T$ and step outward in one-year intervals: dashed segments backward ($T_T-1$, $T_T-2$, \dots) into the rising phase and solid segments forward ($T_T+1$, $T_T+2$, \dots) into the declining phase.}
  \label{fig:CS}
\end{figure}

\subsection{Physical Basis of the Results} \label{sec:phys}

We now elucidate the physical reason for finding strong correlations only during a particular window of the solar cycle.


The poloidal field generated by the decay of active regions in a cycle first reverses the old/opposite polarity polar field that exists near the poles, and then the new field grows. Usually, one would naively expect that the active regions from about half of the cycle are used in reversing the DM, and the remaining half is spent developing the new DM, which is the seed for the next sunspot cycle. However, the strong correlations already at $\tau\geq - 1$ in \Fig{fig:lag} imply that the active regions during the rising phase not only reverse the previous polarity field but also begin to determine the strength of the DM for the next cycle.
We cannot precisely identify from which phase of the solar cycle the active regions begin contributing to the new cycle's DM in the SFT simulations, because we always start our simulations from solar minimum ($T_0$) with initial conditions from the previous (full) cycle simulation. However, we can vary the start time in the algebraic and empirical models to identify this. Thus, we compute the DM for different window sizes by varying the initial point of the window. The results are shown in \Tab{tab:backward}. We find that as we go forward from cycle minimum ($T_0$) toward the peak/transition time ($T_T$), i.e., we exclude more and more active regions' contributions that go to reverse the previous DM, the correlation with the next cycle strength increases slightly. We also note that as long as the end point of our window is $T_T + 1$ years, the correlation is already significant even when the start time is $T_T$. Further increasing the window size by going backward, i.e., $T_T-1$, $T_T-2$, etc, increases the correlation.
The correlation is becoming strongest in a window of about $T_T-2 \to T_T+1$ years, i.e., covering the late part of the rising phase and the peak phase of the solar cycle.

Now, let us understand why active regions in the declining phase, more specifically after $T_T+1$ years, do not contribute to the correlation.
The reason is not that they do not add to the growth of the DM at the cycle's end, but that their contributions are more or less predictable. This stems from a fundamental feature of the solar cycle: all cycles decline at the same rate in their late phase \citep{W55}. Specifically, the total sunspot number in each year decreases at the same rate with the mean latitude of sunspot positions \citep{CS16}. In \Fig{fig:CS}, we show the total sunspot area multiplied by the mean tilt versus the mean latitude in each year bin. As sunspot area, tilt, and latitude are the primary parameters determining the DM and their variations in the declining phase are nearly predictable, the correlations between various predictors in \Fig{fig:lag}/\Tab{tab:lagSSN_AH} do not increase much after about $T_T + 1$ years (slight decreases in correlations near the cycle end are due to the disturbance of the DM caused by the cumulative effects of anti-Hale active regions; \citealt{Ca13, Cameron2016}). In other words, the remaining phase of the solar cycle contributes more or less equally to the strength of the DM or the next solar cycle. Hence, we can predict the amplitude of the next solar cycle once the cycle crosses the transition period (or unambiguously enters the decline phase).

A recent study by \citet{Gao26} showed that the mean tilt angle ($\gamma_0$) of active regions at low latitudes ($<10^\circ$), which are mostly observed during the cycle's declining phase, correlates with the amplitude of the next sunspot cycle. When considering the error ranges in the tilt angle, we find that this correlation is not robust, and that in the MWO tilt angle data it is degraded. Further, we find that $A_{\rm tot}\gamma_0/\langle|\lambda|\rangle$, for the low-latitude active regions does not show a significant correlation with the amplitude of the next cycle. This further underscores that the declining phase of the cycle, when all cycles decay at the same rate, adds no predictive information about the next cycle.

\subsection{Prediction of Cycle 26} \label{sec:pred}

The ongoing Cycle 25 has passed its maximum period; specifically, in 2025 October, we are at $T_T + 1$ years. And we have observed that the correlations are strongest when considering the window until that time (\Fig{fig:lag}). Hence, we utilize all the active regions until 2025 October and measure their contributions to the DM using all three models and exploit the linear relations between the respective DM and the next sunspot cycle amplitudes. As simulations with tilt scatter and 8\% anti-Hale cases were the most realistic, we consider these for the prediction using SFT and algebraic models whose correlation values are listed in \Tab{tab:lagSSN_AH}. Finally, we obtain the predictions for the amplitude of Cycle 26. We repeat each exercise by moving the end point of the window by $\pm 3$ months in 1 month steps, and for each case, we perform 10 additional simulations with random realizations of the tilt angle (see \App{app:detpred} for details).
In algebraic and empirical models, we perform 12 additional forecasts by excluding the active regions from the initial years of the solar cycle that mostly go into reversing the old DM; windows for active region used in these cases are: $T_T - 2 + \tau \to T_T + 1$ years, where $\tau$ goes from 0 to $-12$ months.
Finally, the means of all these forecasts for each model are summarized in \Tab{tab:pred}. Despite using three different methods and the uncertainty in the start time of the window in the algebraic and empirical models (to exclude the active regions that are expected to cancel the old DM), the predicted peak sunspot numbers for Solar Cycle 26 from each model are not too different. The mean of all the predicted sunspot numbers is $139\pm27$. Therefore, we expect the next solar cycle to be about 30\% weaker to 3\% stronger than the ongoing Cycle 25 (of peak sunspot number 161).

\begin{deluxetable}{cccc}
\tablecaption{Predicted Amplitudes of the Sunspot Number of Solar Cycle 26 Using Three Models. The Overall Prediction Is in the Last Column. \label{tab:pred}}
\tablehead{
\colhead{SFT} & \colhead{Algebraic} & \colhead{Empirical} & \colhead{Overall Prediction}
}
\startdata
$132 \pm 25$ & $133 \pm 28$ & $152 \pm 28$ & $139 \pm 27$
\enddata
\end{deluxetable}

\begin{figure*}
  \centering
  \includegraphics[width=0.95\textwidth]{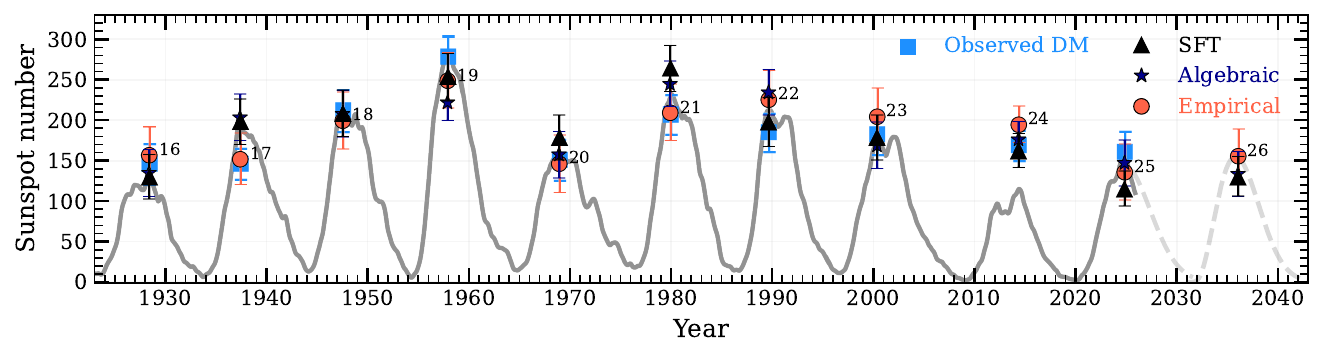}
  \caption{Comparison of the predicted peak sunspot numbers using DM computed from SFT (black triangles), algebraic (blue asterisk), and empirical (red circle) models with respect to the observed data. The window used for these predictions is $T_0 \to T_T+1$ years. The blue squares represent the predicted sunspot numbers based on the peaks of observed/proxy DM.}
  \label{fig:pred}
\end{figure*}

We have also demonstrated that our prediction method with a window size of $T_T+1$ years performs well on past cycles (\Fig{fig:pred}). Hindcast peaks also agree well with those derived solely from the observed DM (blue squares), the most reliable precursor of the solar cycle at present. Certainly, for Cycle 24, the predicted peak deviates appreciably from the observed one. However, by increasing the end point of our active region window from $T_T+1$ to $T_T+2$ or even to the cycle end and repeating the SFT simulation several times by randomly making 8\% active regions anti-Hale, we find a similar deviation (with peak sunspot number $\approx 160 \pm 40$ for Cycle 24).
Interestingly, the predicted sunspot number based on the
observed DM at the minimum of Cycle 23
coincides with our prediction. This implies that this deviation in the prediction is primarily not due to excluding the effects of anomalous (anti-Hale) active regions appearing in the declining phase \citep{Ca13} beyond our active region window, but because of additional physics such as weaker meridional circulation, as expected by its longer duration \citep{Kar10}.
The observed anomalous variation of zonal flow in Cycle 24 \citep{KH25} also indicates that something unusual happened in this cycle that is not captured in our model.


\section{Conclusion and Discussion} \label{sec:conclusion}

Using three \bl-type models of widely different complexity and observations of active regions spanning over a century, we have shown that the amplitude of a solar cycle is largely fixed by the active regions of the previous cycle that emerge during the late-rising and maximum phases. Regions emerging about one year after the transition time (separating the rising and declining phases) contribute relatively little to the prediction because all cycles decline in essentially the same way, making their late contributions to the DM
nearly predictable.
The amplitude of a cycle can therefore be forecast, to a useful approximation, as soon as it unambiguously enters its declining phase, years before the solar minimum on which conventional precursor methods rely. The peak sunspot numbers predicted by this method for the past 10 cycles match well with predictions based solely on the observed/proxy DM. Applying our method to the active regions of Cycle 25 observed through 2025 October, when the cycle has clearly entered its declining phase, we forecast the peak sunspot number of $139 \pm 27$ for Cycle 26.

We emphasize that our method is distinct from past approaches to early solar cycle predictions, which, for example, rely on the constancy of the DM in the late-phase inferred from recent cycles \citep{Iijima17, Kumar21} or on the SFT models with synthetic active regions for the remaining phase of the solar cycle \citep{HU16, Cameron2016, Jiang2018, BN18, UH18, Wang26}. A limitation of our study is that it does not capture the variation in the meridional flow, which may introduce variations in the DM \citep{YNM08, Kar10, UH14b, HC19, VK24}. As the information on this flow for the past cycles is not complete \citep{Gonz06, Gonz10, GR08, HR10, Hathaway22}, we refrain from altering its value in our SFT model. Another uncertainty is the unavailability of high-quality, homogeneous, long-term data of active regions from magnetic information. The active regions we have considered are derived from multiple sources and from white-light measurements (except in recent years), which lack polarity information, including anti-Hale fraction. Since active regions are the source of DM, uncertainties in their observed properties propagate into the predicted DM.
The bipolar approximation we use to deposit active regions into our model does not fully capture the true morphology of the complex multipole magnetic structures in many real active regions \citep{Yeates20}.
Despite these uncertainties, our early forecast of Cycle 26, with roughly a decade of lead time, demonstrates the potential of physics-based solar-cycle prediction well before solar minimum and provides advance information about the long-term space environment.


\begin{acknowledgments}
B.B.K. acknowledges the financial support from the Indian Space Research Organisation (project no. ISRO/RES/RAC-S/IITBHU/2024-25). The discussion with Anu Sreedevi about the tilt angle is highly appreciated.
\end{acknowledgments}

\begin{contribution}
\textit{All authors contributed equally to this work.}
\end{contribution}


\appendix


This appendix provides additional information that may be useful for experts to reproduce or assess the robustness of our predictions.

\section{Transition Times} \label{app:trans}

\begin{figure}
  \centering
  \includegraphics[width=\columnwidth]{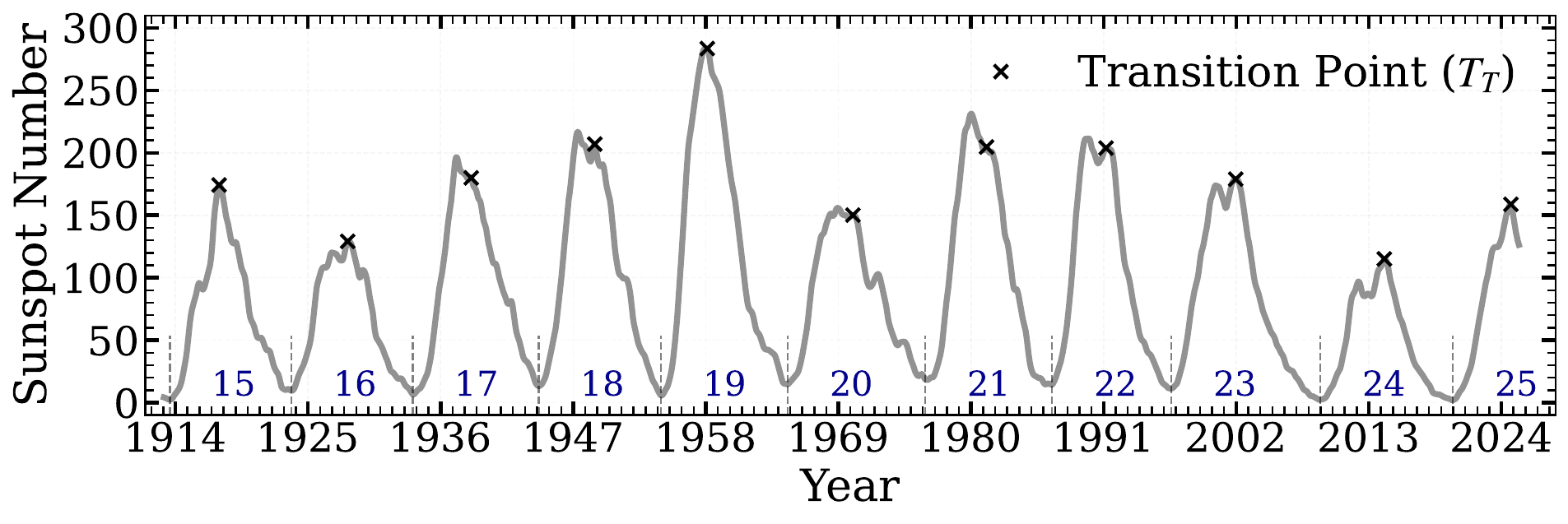}
  \caption{The times of cycle beginning $T_0$ and the transition time $T_T$ (the end of active phase or the beginning of declining phase) are marked respectively by vertical dashed lines and crosses.}
  \label{fig:T0TR}
\end{figure}

\Fig{fig:T0TR} marks the values of start time ($T_0$) and the transition time ($T_T$) that separate the rising and declining phases of a cycle used in our study.

\section{Correlation Values} \label{app:corr}

\Tabss{tab:lagSSN}{tab:lagDM} keep records of all the correlation coefficients (and $p$ values) between the computed DM and the amplitude of the next sunspot cycle or the observed DM of the same cycle for all three models at different window sizes and different cases mentioned in the title.

\begin{deluxetable}{lccc}
\tablecaption{Linear (Pearson) Correlation Coefficients (and $p$ Values in Parentheses) between the Modeled DM at Different Window Sizes (in Years) and the Observed Amplitude of the Next Sunspot Cycle from All Three Models Without Scatter in Tilt Angle and no Anti-Hale Active Region. \label{tab:lagSSN}}
\tablehead{
\colhead{Cycle Window} & \colhead{SFT} & \colhead{Algebraic} & \colhead{Empirical}
}
\startdata
$T_0 \to T_T-2$ & $-$0.06 (0.875) & 0.35 (0.315) & 0.30 (0.394) \\
$T_0 \to T_T-1$ & 0.76 (0.014) & 0.72 (0.019) & 0.62 (0.057) \\
$T_0 \to T_T$   & 0.89 (0.001) & 0.80 (0.006) & 0.75 (0.013) \\
$T_0 \to T_T+1$ & 0.90 (0.000) & 0.86 (0.002) & 0.79 (0.007) \\
$T_0 \to T_T+2$ & 0.84 (0.002) & 0.83 (0.003) & 0.80 (0.005) \\
$T_0 \to T_T+3$ & 0.77 (0.009) & 0.80 (0.005) & 0.80 (0.005) \\
$T_0 \to T_T+4$ & 0.72 (0.020) & 0.76 (0.010) & 0.74 (0.014)
\enddata
\end{deluxetable}

\begin{deluxetable}{lccc}
\tablecaption{Same as \Tab{tab:lagSSN} but with the Observed DM (Proxy) at the End of the Same Cycle \label{tab:lagDM}}
\tablehead{
\colhead{Cycle Window} & \colhead{SFT} & \colhead{Algebraic} & \colhead{Empirical}
}
\startdata
$T_0 \to T_T-2$ & $-$0.09 (0.814) & 0.41 (0.239) & 0.47 (0.172) \\
$T_0 \to T_T-1$ & 0.63 (0.052) & 0.79 (0.010) & 0.79 (0.007) \\
$T_0 \to T_T$   & 0.81 (0.005) & 0.81 (0.005) & 0.95 (0.000) \\
$T_0 \to T_T+1$ & 0.81 (0.004) & 0.86 (0.001) & 0.95 (0.000) \\
$T_0 \to T_T+2$ & 0.71 (0.021) & 0.76 (0.011) & 0.90 (0.000) \\
$T_0 \to T_T+3$ & 0.65 (0.040) & 0.71 (0.022) & 0.87 (0.001) \\
$T_0 \to T_T+4$ & 0.61 (0.059) & 0.69 (0.028) & 0.84 (0.002)
\enddata
\end{deluxetable}

\begin{deluxetable}{cccc}
\tablecaption{Predicted Value of the Peak of Solar Cycle~26 Employing the Correlations between DM$_{\rm MOD}$ and the Peak of the Next Sunspot Cycle \label{tab:detailed_pred}}
\tablehead{
\colhead{Sliding Window} & \multicolumn{3}{c}{Predicted Peak Sunspot Number} \\
\cline{2-4}
\colhead{$\tau$ (months)} & \colhead{SFT} & \colhead{Algebraic} & \colhead{Empirical}
}
\startdata
\multicolumn{4}{c}{Set I (window: $T_0 \to T_T + 1 + \tau$)} \\
\hline
$-3$ & $137 \pm 25$ & $146 \pm 31$ & $154 \pm 30$ \\
$-2$ & $134 \pm 24$ & $139 \pm 30$ & $157 \pm 30$ \\
$-1$ & $133 \pm 25$ & $136 \pm 29$ & $156 \pm 30$ \\
$0$  & $130 \pm 25$ & $133 \pm 28$ & $155 \pm 30$ \\
$+1$ & $129 \pm 25$ & $131 \pm 28$ & \nodata \\
$+2$ & $134 \pm 24$ & $129 \pm 27$ & \nodata \\
$+3$ & $127 \pm 25$ & $130 \pm 27$ & \nodata \\
\hline
\multicolumn{4}{c}{Set II (window: $T_T - 2 + \tau \to T_T + 1$)} \\
\hline
$0$   & \nodata & $131 \pm 26$ & $149 \pm 25$ \\
$-1$  & \nodata & $131 \pm 26$ & $147 \pm 25$ \\
$-2$  & \nodata & $132 \pm 27$ & $148 \pm 26$ \\
$-3$  & \nodata & $132 \pm 26$ & $150 \pm 26$ \\
$-4$  & \nodata & $132 \pm 26$ & $148 \pm 24$ \\
$-5$  & \nodata & $132 \pm 27$ & $147 \pm 24$ \\
$-6$  & \nodata & $132 \pm 26$ & $146 \pm 26$ \\
$-7$  & \nodata & $131 \pm 26$ & $149 \pm 25$ \\
$-8$  & \nodata & $131 \pm 27$ & $147 \pm 24$ \\
$-9$  & \nodata & $132 \pm 26$ & $148 \pm 24$ \\
$-10$ & \nodata & $132 \pm 27$ & $148 \pm 25$ \\
$-11$ & \nodata & $132 \pm 27$ & $152 \pm 25$ \\
$-12$ & \nodata & $132 \pm 27$ & $152 \pm 25$
\enddata
\tablecomments{In Set I, the end point of the cycle window, $T_0 \to T_T + 1$ years, is varied by $\tau$ months listed in the first column, while in Set II, the starting point of the window, $T_T-2 \to T_T+1$ years, is varied. Results recorded in each row are repeated with ten random realizations of tilt angle and the mean is obtained. Error ranges are obtained from the standard deviation of the residual obtained from the fitted line and the observed cycle amplitude.}
\end{deluxetable}

\begin{deluxetable}{ccc}
\tablecaption{Same as \Tab{tab:detailed_pred}, but Here All Active Regions Obey the Hale Polarity Rule and Their Tilt Is Computed Strictly Using Joy's Law \label{tab:pred_no_AH}}
\tablehead{
\colhead{Sliding Window} & \multicolumn{2}{c}{Predicted Peak Sunspot Number} \\
\cline{2-3}
\colhead{$\tau$ (months)} & \colhead{SFT} & \colhead{Algebraic}
}
\startdata
\multicolumn{3}{c}{Set I (window: $T_0 \to T_T + 1 + \tau$)} \\
\hline
$-3$ & $132 \pm 21$ & $139 \pm 29$ \\
$-2$ & $129 \pm 21$ & $134 \pm 28$ \\
$-1$ & $129 \pm 22$ & $131 \pm 27$ \\
$0$  & $126 \pm 21$ & $127 \pm 25$ \\
$+1$ & $126 \pm 21$ & $124 \pm 24$ \\
$+2$ & $126 \pm 21$ & $123 \pm 23$ \\
$+3$ & $124 \pm 21$ & $123 \pm 23$ \\
\hline
\multicolumn{3}{c}{Set II (window: $T_T - 2 + \tau \to T_T + 1$)} \\
\hline
$0$   & \nodata & $120 \pm 20$ \\
$-1$  & \nodata & $120 \pm 21$ \\
$-2$  & \nodata & $120 \pm 22$ \\
$-3$  & \nodata & $122 \pm 22$ \\
$-4$  & \nodata & $122 \pm 22$ \\
$-5$  & \nodata & $123 \pm 22$ \\
$-6$  & \nodata & $123 \pm 22$ \\
$-7$  & \nodata & $122 \pm 22$ \\
$-8$  & \nodata & $123 \pm 22$ \\
$-9$  & \nodata & $124 \pm 22$ \\
$-10$ & \nodata & $124 \pm 22$ \\
$-11$ & \nodata & $124 \pm 22$ \\
$-12$ & \nodata & $124 \pm 22$
\enddata
\end{deluxetable}

\section{Additional Simulations} \label{app:robust}

In addition to the various cases reported in the main text, we have checked the robustness of our results in the following ways.
(i) Usually, the sunspot emergence begins a few months to a year before the previous cycle ends. Thus, at solar minimum, we lose a few active regions appearing at high latitudes or a few active regions from the end of cycle $n-1$ are included in cycle $n$. To avoid this overlap, we have removed one year data at the solar minimum from each end and repeated all the correlations computed so far.
(ii) We have tilt angle data from different sources at different epochs with some overlapping window: KK (1906--1987) covering Cycles 15--21, and MWO (1917--1985) covering Cycles 16--21, DPD (1976--2014) covering Cycles 21--23 and a bit of Cycle 24, and lastly magnetogram tilt data from ARISE (1996--2025) covering Cycles 24--25. So we can have many permutations of tilt data, with appropriate scaling to ensure they are consistent with each other.
We find that the following cases have the minimum deviation and all values are within 1$\sigma$ of the values calculated by \citet{Jiao21}.
Case I: KK for Cycle 15, MWO for Cycles 16--21, DPD for Cycles 22--24 (partially), and then ARISE for Cycles 24--25.
Case II: KK for Cycles 15--21, DPD for Cycles 22--23, and ARISE for Cycles 24--25.
Although we have presented the results for Case I, Case II also produces similar results.
(iii) Next, we have repeated simulations using the SFT and algebraic models at different values of diffusivity and meridional flow speed. We find that increasing the diffusivity or reducing the meridional flow speed decreases the correlation values slightly; however, the general trend of our results remains consistent. Finally, we have explored the sensitivity of the radial decay term. Specifically, we perform additional simulations at $\tau = 3$, 4, and 10 years keeping other parameters unchanged and at $\tau = 5.7$ years with $\eta = 350$ km$^2$~s$^{-1}$, as taken in \citet{CS07}. We find that the correlations remain nearly unchanged except for the case of $\tau=10$ years, for which the correlations are degraded by about 5\%.

\section{Detailed Forecast of Cycle 26} \label{app:detpred}

Finally, \Tab{tab:detailed_pred} tabulates the forecast for the peak sunspot number of Cycle 26 from different methods using different windows of the solar cycle mentioned in the title. The arithmetic mean of all these forecasts is presented in \Tab{tab:pred}. We note that only in SFT and algebraic models, we considered the scatter in Joy's law tilt angle with 8\% anti-Hale active regions. Further, in the empirical model, predictions using the window beyond $T_T+1$ years are not conducted because tilt data beyond 2025 October are unavailable.
\Tab{tab:pred_no_AH} presents the same results as \Tab{tab:detailed_pred}, but in these cases, the tilt angle is computed from Joy's law only, i.e., there is no scatter and no anti-Hale. We observe that the forecasts for Cycle 26 sunspot number obtained from the simulations with anti-Hale active regions and tilt scatter are not markedly different.

\bibliographystyle{aasjournalv7}
\bibliography{references}

@ARTICLE{sreedevi25,
     author = {{Sreedevi}, Anu and {Karak}, Bidya Binay and {Jha}, Bibhuti Kumar and {Gupta}, Rambahadur and {Banerjee}, Dipankar},
        title = "{Observed Joy's Law of Bipolar Magnetic Region Tilts at Emergence Supports the Thin Flux Tube Model}",
      journal = {\apjl},
         year = 2025,
        month = dec,
       volume = {994},
       number = {2},
          eid = {L40},
        pages = {L40},
          doi = {10.3847/2041-8213/ae1c1b},
archivePrefix = {arXiv},
       eprint = {2511.03558},
 primaryClass = {astro-ph.SR},
       adsurl = {https://ui.adsabs.harvard.edu/abs/2025ApJ...994L..40S}
}

@ARTICLE{Jha20,
       author = {{Jha}, Bibhuti Kumar and {Karak}, Bidya Binay and {Mandal}, Sudip and
         {Banerjee}, Dipankar},
        title = "{Magnetic Field Dependence of Bipolar Magnetic Region Tilts on the Sun: Indication of Tilt Quenching}",
      journal = {\apjl},
         year = 2020,
        month = jan,
       volume = {889},
       number = {1},
          eid = {L19},
        pages = {L19},
          doi = {10.3847/2041-8213/ab665c},
archivePrefix = {arXiv},
       eprint = {1912.13223},
 primaryClass = {astro-ph.SR},
       adsurl = {https://ui.adsabs.harvard.edu/abs/2020ApJ...889L..19J}
}

@ARTICLE{Das10,
   author = {{Dasi-Espuig}, M. and {Solanki}, S.~K. and {Krivova}, N.~A. and
	{Cameron}, R. and {Pe{\~n}uela}, T.},
    title = "{Sunspot group tilt angles and the strength of the solar cycle}",
  journal = {\aap},
archivePrefix = "arXiv",
   eprint = {1005.1774},
 primaryClass = "astro-ph.SR",
     year = 2010,
    month = jul,
   volume = 518,
      eid = {A7},
    pages = {A7},
      doi = {10.1051/0004-6361/201014301},
   adsurl = {http://adsabs.harvard.edu/abs/2010A%26A...518A...7D}
}

@ARTICLE{Das13,
       author = {{Dasi-Espuig}, M. and {Solanki}, S.~K. and {Krivova}, N.~A. and {Cameron}, R. and {Pe{\~n}uela}, T.},
        title = "{Sunspot group tilt angles and the strength of the solar cycle (Corrigendum)}",
  journal = {\aap},
   volume = 556,
      eid = {C3},
    pages = {1},
         year = 2013,
        month = aug,
          doi = {10.1051/0004-6361/201014301e},
       adsurl = {https://ui.adsabs.harvard.edu/abs/2013A&A...556C...3D}
}

@ARTICLE{Bhowmik23,
       author = {{Bhowmik}, Prantika and {Jiang}, Jie and {Upton}, Lisa and {Lemerle}, Alexandre and {Nandy}, Dibyendu},
        title = "{Physical Models for Solar Cycle Predictions}",
      journal = {\ssr},
         year = 2023,
        month = aug,
       volume = {219},
       number = {5},
          eid = {40},
        pages = {40},
          doi = {10.1007/s11214-023-00983-x},
archivePrefix = {arXiv},
       eprint = {2303.12648},
 primaryClass = {astro-ph.SR},
       adsurl = {https://ui.adsabs.harvard.edu/abs/2023SSRv..219...40B}
}

@ARTICLE{BKK23,
       author = {{Biswas}, Akash and {Karak}, Bidya Binay and {Kumar}, Pawan},
        title = "{Exploring the reliability of polar field rise rate as a precursor for an early prediction of solar cycle}",
      journal = {\mnras},
         year = 2023,
        month = dec,
       volume = {526},
       number = {3},
        pages = {3994-4003},
          doi = {10.1093/mnras/stad2966},
archivePrefix = {arXiv},
       eprint = {2308.01155},
 primaryClass = {astro-ph.SR},
       adsurl = {https://ui.adsabs.harvard.edu/abs/2023MNRAS.526.3994B}
}

@ARTICLE{BKC22,
       author = {{Biswas}, Akash and {Karak}, Bidya Binay and {Cameron}, Robert},
        title = "{Toroidal Flux Loss due to Flux Emergence Explains why Solar Cycles Rise Differently but Decay in a Similar Way}",
      journal = {\prl},
         year = 2022,
        month = dec,
       volume = {129},
       number = {24},
          eid = {241102},
        pages = {241102},
          doi = {10.1103/PhysRevLett.129.241102},
archivePrefix = {arXiv},
       eprint = {2210.07061},
 primaryClass = {astro-ph.SR},
       adsurl = {https://ui.adsabs.harvard.edu/abs/2022PhRvL.129x1102B}
}

@ARTICLE{Ba61,
   author = {{Babcock}, H.~W.},
    title = "{The Topology of the Sun's Magnetic Field and the 22-YEAR Cycle.}",
  journal = {\apj},
     year = 1961,
    month = mar,
   volume = 133,
    pages = {572},
      doi = {10.1086/147060},
   adsurl = {http://adsabs.harvard.edu/abs/1961ApJ...133..572B}
}

@ARTICLE{Clark06,
       author = {{Clark}, Stuart},
        title = "{The dark side of the Sun}",
      journal = {\nat},
         year = 2006,
        month = may,
       volume = {441},
       number = {7092},
        pages = {402-404},
          doi = {10.1038/441402a},
       adsurl = {https://ui.adsabs.harvard.edu/abs/2006Natur.441..402C}
}

@ARTICLE{Chen11,
       author = {{Chen}, P.~F.},
        title = "{Coronal Mass Ejections: Models and Their Observational Basis}",
      journal = {Living Reviews in Solar Physics},
         year = 2011,
        month = dec,
       volume = {8},
       number = {1},
          eid = {1},
        pages = {1},
          doi = {10.12942/lrsp-2011-1},
       adsurl = {https://ui.adsabs.harvard.edu/abs/2011LRSP....8....1C}
}

@ARTICLE{Cliver22,
       author = {{Cliver}, Edward W. and {Schrijver}, Carolus J. and {Shibata}, Kazunari and {Usoskin}, Ilya G.},
        title = "{Extreme solar events}",
      journal = {Living Reviews in Solar Physics},
         year = 2022,
        month = dec,
       volume = {19},
       number = {1},
          eid = {2},
        pages = {2},
          doi = {10.1007/s41116-022-00033-8},
archivePrefix = {arXiv},
       eprint = {2205.09265},
 primaryClass = {astro-ph.SR},
       adsurl = {https://ui.adsabs.harvard.edu/abs/2022LRSP...19....2C}
}

@ARTICLE{CB11,
       author = {{Charbonneau}, Paul and {Barlet}, Guillaume},
        title = "{The dynamo basis of solar cycle precursor schemes}",
      journal = {Journal of Atmospheric and Solar-Terrestrial Physics},
         year = 2011,
        month = feb,
       volume = {73},
       number = {2-3},
        pages = {198-206},
          doi = {10.1016/j.jastp.2009.12.020},
       adsurl = {https://ui.adsabs.harvard.edu/abs/2011JASTP..73..198C}
}

@ARTICLE{CS07,
   author = {{Cameron}, R. and {Sch{\"u}ssler}, M.},
    title = "{Solar Cycle Prediction Using Precursors and Flux Transport Models}",
  journal = {\apj},
   eprint = {astro-ph/0612693},
     year = 2007,
    month = apr,
   volume = 659,
    pages = {801-811},
      doi = {10.1086/512049},
   adsurl = {http://adsabs.harvard.edu/abs/2007ApJ...659..801C}
}

@ARTICLE{CS16,
   author = {{Cameron}, R.~H. and {Sch{\"u}ssler}, M.},
    title = "{The turbulent diffusion of toroidal magnetic flux as inferred from properties of the sunspot butterfly diagram}",
  journal = {\aap},
archivePrefix = "arXiv",
   eprint = {1604.07340},
 primaryClass = "astro-ph.SR",
     year = 2016,
    month = jun,
   volume = 591,
      eid = {A46},
    pages = {A46},
      doi = {10.1051/0004-6361/201527284},
   adsurl = {http://adsabs.harvard.edu/abs/2016A%26A...591A..46C}
}

@ARTICLE{CS15,
   author = {{Cameron}, R. and {Sch{\"u}ssler}, M.},
    title = "{The crucial role of surface magnetic fields for the solar dynamo}",
  journal = {Science},
archivePrefix = "arXiv",
   eprint = {1503.08469},
 primaryClass = "astro-ph.SR",
     year = 2015,
    month = mar,
   volume = 347,
    pages = {1333-1335},
      doi = {10.1126/science.1261470},
   adsurl = {http://adsabs.harvard.edu/abs/2015Sci...347.1333C}
}

@ARTICLE{Ca13,
   author = {{Cameron}, R.~H. and {Dasi-Espuig}, M. and {Jiang}, J. and {I{\c s}{\i}k}, E. and 
	{Schmitt}, D. and {Sch{\"u}ssler}, M.},
    title = "{Limits to solar cycle predictability: Cross-equatorial flux plumes}",
  journal = {\aap},
archivePrefix = "arXiv",
   eprint = {1308.2827},
 primaryClass = "astro-ph.SR",
     year = 2013,
    month = sep,
   volume = 557,
      eid = {A141},
    pages = {A141},
      doi = {10.1051/0004-6361/201321981},
   adsurl = {http://adsabs.harvard.edu/abs/2013A%26A...557A.141C}
}

@ARTICLE{CCJ07,
   author = {{Choudhuri}, A.~R. and {Chatterjee}, P. and {Jiang}, J.},
    title = "{Predicting Solar Cycle 24 With a Solar Dynamo Model}",
  journal = {Physical Review Letters},
   eprint = {astro-ph/0701527},
     year = 2007,
    month = mar,
   volume = 98,
   number = 13,
      eid = {131103},
    pages = {131103},
      doi = {10.1103/PhysRevLett.98.131103},
   adsurl = {http://adsabs.harvard.edu/abs/2007PhRvL..98m1103C}
}

@ARTICLE{DeVore84,
       author = {{DeVore}, C.~R. and {Boris}, J.~P. and {Sheeley}, Jr., N.~R.},
        title = "{The concentration of the large-scale solar magnetic field by a meridional surface flow}",
      journal = {\solphys},
         year = 1984,
        month = may,
       volume = {92},
       number = {1-2},
        pages = {1-14},
          doi = {10.1007/BF00157230},
       adsurl = {https://ui.adsabs.harvard.edu/abs/1984SoPh...92....1D}
}

@ARTICLE{Dey25,
       author = {{Dey}, Bidisha and {Sreedevi}, Anu and {Karak}, Bidya Binay},
        title = "{Role of Sunspot Latitude versus Tilt in Determining the Polar Field and Amplitude of the Next Cycle: Cause of the Weak Solar Cycle 20}",
      journal = {\apj},
         year = 2025,
        month = nov,
       volume = {993},
       number = {2},
          eid = {196},
        pages = {196},
          doi = {10.3847/1538-4357/ae0ccb},
archivePrefix = {arXiv},
       eprint = {2509.17146},
 primaryClass = {astro-ph.SR},
       adsurl = {https://ui.adsabs.harvard.edu/abs/2025ApJ...993..196D}
}

@ARTICLE{Eddy,
   author = {{Eddy}, J.~A.},
    title = "{The Maunder Minimum}",
  journal = {Science},
     year = 1976,
    month = jun,
   volume = 192,
    pages = {1189-1202},
      doi = {10.1126/science.192.4245.1189},
   adsurl = {http://adsabs.harvard.edu/abs/1976Sci...192.1189E}
}

@ARTICLE{Gao26,
       author = {{Gao}, P.~X.},
        title = "{Tilt Angles of Sunspot Groups in Different Latitude Bands and the Amplitude of the Next Solar Cycle}",
      journal = {\apj},
         year = 2026,
        month = mar,
       volume = {999},
       number = {2},
          eid = {161},
        pages = {161},
          doi = {10.3847/1538-4357/ae42c6},
       adsurl = {https://scixplorer.org/abs/2026ApJ...999..161G}
}

@article{GEORGOULIS2024,
title = {Prediction of solar energetic events impacting space weather conditions},
journal = {Advances in Space Research},
year = {2024},
issn = {0273-1177},
doi = {https://doi.org/10.1016/j.asr.2024.02.030},
url = {https://www.sciencedirect.com/science/article/pii/S027311772400173X},
author = {Manolis K. Georgoulis and Stephanie L. Yardley and Jordan A. Guerra and Sophie A. Murray and Azim Ahmadzadeh and Anastasios Anastasiadis and Rafal Angryk and Berkay Aydin and Dipankar Banerjee and Graham Barnes and Alessandro Bemporad and Federico Benvenuto and D. Shaun Bloomfield and Monica Bobra and Cristina Campi and Enrico Camporeale and Craig E. DeForest and A. Gordon Emslie and David Falconer and Li Feng and Weiqun Gan and Lucie M. Green and Sabrina Guastavino and Mike Hapgood and Dustin Kempton and Irina Kitiashvili and Ioannis Kontogiannis and Marianna B. Korsos and K.D. Leka and Paolo Massa and Anna Maria Massone and Dibyendu Nandy and Alexander Nindos and Athanasios Papaioannou and Sung-Hong Park and Spiros Patsourakos and Michele Piana and Nour E. Rawafi and Viacheslav M. Sadykov and Shin Toriumi and Angelos Vourlidas and Haimin Wang and Jason T. {L. Wang} and Kathryn Whitman and Yihua Yan and Andrei N. Zhukov},
}

@ARTICLE{GR08,
       author = {{Gizon}, Laurent and {Rempel}, Matthias},
        title = "{Observation and Modeling of the Solar-Cycle Variation of the Meridional Flow}",
      journal = {\solphys},
         year = 2008,
        month = sep,
       volume = {251},
       number = {1-2},
        pages = {241-250},
          doi = {10.1007/s11207-008-9162-3},
archivePrefix = {arXiv},
       eprint = {0803.0950},
 primaryClass = {astro-ph},
       adsurl = {https://ui.adsabs.harvard.edu/abs/2008SoPh..251..241G}
}

@ARTICLE{Gonz10,
       author = {{Gonz{\'a}lez Hern{\'a}ndez}, I. and {Howe}, R. and {Komm}, R. and {Hill}, F.},
        title = "{Meridional Circulation During the Extended Solar Minimum: Another Component of the Torsional Oscillation?}",
      journal = {\apjl},
         year = 2010,
        month = apr,
       volume = {713},
       number = {1},
        pages = {L16-L20},
          doi = {10.1088/2041-8205/713/1/L16},
archivePrefix = {arXiv},
       eprint = {1003.1685},
 primaryClass = {astro-ph.SR},
       adsurl = {https://ui.adsabs.harvard.edu/abs/2010ApJ...713L..16G}
}

@ARTICLE{Gonz06,
       author = {{Gonz{\'a}lez Hern{\'a}ndez}, I. and {Komm}, R. and {Hill}, F. and {Howe}, R. and {Corbard}, T. and {Haber}, D.~A.},
        title = "{Meridional Circulation Variability from Large-Aperture Ring-Diagram Analysis of Global Oscillation Network Group and Michelson Doppler Imager Data}",
      journal = {\apj},
         year = 2006,
        month = feb,
       volume = {638},
       number = {1},
        pages = {576-583},
          doi = {10.1086/498642},
       adsurl = {https://ui.adsabs.harvard.edu/abs/2006ApJ...638..576G}
}

@ARTICLE{Guo21,
       author = {{Guo}, Wei and {Jiang}, Jie and {Wang}, Jing-Xiu},
        title = "{A Dynamo-Based Prediction of Solar Cycle 25}",
      journal = {\solphys},
         year = 2021,
        month = sep,
       volume = {296},
       number = {9},
          eid = {136},
        pages = {136},
          doi = {10.1007/s11207-021-01878-2},
archivePrefix = {arXiv},
       eprint = {2108.01412},
 primaryClass = {astro-ph.SR},
       adsurl = {https://ui.adsabs.harvard.edu/abs/2021SoPh..296..136G}
}

@ARTICLE{Hathaway22,
       author = {{Hathaway}, David H. and {Upton}, Lisa A. and {Mahajan}, Sushant S.},
        title = "{Variations in differential rotation and meridional flow within the Sun's surface shear layer 1996─2022}",
      journal = {Frontiers in Astronomy and Space Sciences},
         year = 2022,
        month = dec,
       volume = {9},
          eid = {419},
        pages = {419},
          doi = {10.3389/fspas.2022.1007290},
archivePrefix = {arXiv},
       eprint = {2212.10619},
 primaryClass = {astro-ph.SR},
       adsurl = {https://scixplorer.org/abs/2022FrASS...907290H}
}

@dataset{hathaway_ARdata,
  author       = {Hathaway, David and
                  Upton, Lisa and
                  Jha, Bibhuti Kumar},
  title        = {A Unified Sunspot Group Dataset (RGO/SOON/NOAA )
                   from 1874 to Present
                  },
  month        = sep,
  year         = 2025,
  publisher    = {Zenodo},
  version      = {1.0.0},
  doi          = {10.5281/zenodo.17108109},
  url          = {https://doi.org/10.5281/zenodo.17108109},
}

@ARTICLE{HU16,
       author = {{Hathaway}, David H. and {Upton}, Lisa A.},
        title = "{Predicting the amplitude and hemispheric asymmetry of solar cycle 25 with surface flux transport}",
      journal = {Journal of Geophysical Research (Space Physics)},
         year = 2016,
        month = nov,
       volume = {121},
       number = {11},
        pages = {10,744-10,753},
          doi = {10.1002/2016JA023190},
archivePrefix = {arXiv},
       eprint = {1611.05106},
 primaryClass = {astro-ph.SR},
       adsurl = {https://ui.adsabs.harvard.edu/abs/2016JGRA..12110744H}
}

@ARTICLE{HR10,
       author = {{Hathaway}, David H. and {Rightmire}, Lisa},
        title = "{Variations in the Sun{\textquoteright}s Meridional Flow over a Solar Cycle}",
      journal = {Science},
         year = 2010,
        month = mar,
       volume = {327},
       number = {5971},
        pages = {1350},
          doi = {10.1126/science.1181990},
       adsurl = {https://ui.adsabs.harvard.edu/abs/2010Sci...327.1350H}
}

@ARTICLE{HC19,
       author = {{Hazra}, Gopal and {Choudhuri}, Arnab Rai},
        title = "{A New Formula for Predicting Solar Cycles}",
      journal = {\apj},
         year = 2019,
        month = aug,
       volume = {880},
       number = {2},
          eid = {113},
        pages = {113},
          doi = {10.3847/1538-4357/ab2718},
archivePrefix = {arXiv},
       eprint = {1811.01363},
 primaryClass = {astro-ph.SR},
       adsurl = {https://ui.adsabs.harvard.edu/abs/2019ApJ...880..113H}
}

@ARTICLE{Hat11,
       author = {{Hathaway}, D.~H.},
        title = "{A Standard Law for the Equatorward Drift of the Sunspot Zones}",
      journal = {\solphys},
         year = 2011,
        month = oct,
       volume = {273},
       number = {1},
        pages = {221-230},
          doi = {10.1007/s11207-011-9837-z},
archivePrefix = {arXiv},
       eprint = {1108.1722},
 primaryClass = {astro-ph.SR},
       adsurl = {https://ui.adsabs.harvard.edu/abs/2011SoPh..273..221H}
}

@ARTICLE{Iijima17,
       author = {{Iijima}, H. and {Hotta}, H. and {Imada}, S. and {Kusano}, K. and {Shiota}, D.},
        title = "{Improvement of solar-cycle prediction: Plateau of solar axial dipole moment}",
      journal = {\aap},
         year = 2017,
        month = nov,
       volume = {607},
          eid = {L2},
        pages = {L2},
          doi = {10.1051/0004-6361/201731813},
archivePrefix = {arXiv},
       eprint = {1710.06528},
 primaryClass = {astro-ph.SR},
       adsurl = {https://ui.adsabs.harvard.edu/abs/2017A&A...607L...2I}
}

@ARTICLE{Jiang19,
       author = {{Jiang}, Jie and {Song}, Qiao and {Wang}, Jing-Xiu and {Baranyi}, T{\"u}nde},
        title = "{Different Contributions to Space Weather and Space Climate from Different Big Solar Active Regions}",
      journal = {\apj},
         year = 2019,
        month = jan,
       volume = {871},
       number = {1},
          eid = {16},
        pages = {16},
          doi = {10.3847/1538-4357/aaf64a},
archivePrefix = {arXiv},
       eprint = {1901.00116},
 primaryClass = {astro-ph.SR},
       adsurl = {https://ui.adsabs.harvard.edu/abs/2019ApJ...871...16J}
}

@ARTICLE{Janssens21,
       author = {{Janssens}, Jan},
        title = "{Prediction of the amplitude of solar cycle 25 using polar faculae observations}",
      journal = {Journal of Space Weather and Space Climate},
         year = 2021,
        month = jan,
       volume = {11},
          eid = {3},
        pages = {3},
          doi = {10.1051/swsc/2020081},
       adsurl = {https://ui.adsabs.harvard.edu/abs/2021JSWSC..11....3J}
}

@ARTICLE{Jithu24,
      author = {{Athalathil}, Jithu J. and {Vaidya}, Bhargav and {Kundu}, Sayan and {Upendran}, Vishal and {Cheung}, Mark C.~M.},
        title = "{Surface Flux Transport Modeling Using Physics-informed Neural Networks}",
      journal = {\apj},
         year = 2024,
        month = nov,
       volume = {975},
       number = {2},
          eid = {258},
        pages = {258},
          doi = {10.3847/1538-4357/ad7d91},
archivePrefix = {arXiv},
       eprint = {2409.01744},
 primaryClass = {astro-ph.SR},
       adsurl = {https://ui.adsabs.harvard.edu/abs/2024ApJ...975..258A}
}

@ARTICLE{Jiao21,
       author = {{Jiao}, Qirong and {Jiang}, Jie and {Wang}, Zi-Fan},
        title = "{Sunspot tilt angles revisited: Dependence on the solar cycle strength}",
      journal = {\aap},
         year = 2021,
        month = sep,
       volume = {653},
          eid = {A27},
        pages = {A27},
          doi = {10.1051/0004-6361/202141215},
archivePrefix = {arXiv},
       eprint = {2106.11615},
 primaryClass = {astro-ph.SR},
       adsurl = {https://ui.adsabs.harvard.edu/abs/2021A&A...653A..27J}
}

@ARTICLE{JCC07,
   author = {{Jiang}, J. and {Chatterjee}, P. and {Choudhuri}, A.~R.},
    title = "{Solar activity forecast with a dynamo model}",
  journal = {\mnras},
archivePrefix = "arXiv",
   eprint = {0707.2258},
     year = 2007,
    month = nov,
   volume = 381,
    pages = {1527-1542},
      doi = {10.1111/j.1365-2966.2007.12267.x},
   adsurl = {http://adsabs.harvard.edu/abs/2007MNRAS.381.1527J}
}

@ARTICLE{JCS14,
   author = {{Jiang}, J. and {Cameron}, R.~H. and {Sch{\"u}ssler}, M.},
    title = "{Effects of the Scatter in Sunspot Group Tilt Angles on the Large-scale Magnetic Field at the Solar Surface}",
  journal = {\apj},
archivePrefix = "arXiv",
   eprint = {1406.5564},
 primaryClass = "astro-ph.SR",
     year = 2014,
    month = aug,
   volume = 791,
      eid = {5},
    pages = {5},
      doi = {10.1088/0004-637X/791/1/5},
   adsurl = {http://adsabs.harvard.edu/abs/2014ApJ...791....5J}
}

@ARTICLE{KH25,
       author = {{Komm}, Rudolf and {Howe}, Rachel},
        title = "{Solar-Cycle Variation of Large-Scale Flows in the Near-Surface Shear Layer from SC 23 to SC 26}",
      journal = {\solphys},
         year = 2025,
        month = nov,
       volume = {300},
       number = {11},
          eid = {149},
        pages = {149},
          doi = {10.1007/s11207-025-02566-1},
       adsurl = {https://scixplorer.org/abs/2025SoPh..300..149K}
}

@ARTICLE{Kar26,
       author = {{Karak}, Bidya Binay},
        title = "{Solar cycle prediction: challenges, progress, and future perspectives}",
      journal = {Reviews of Modern Plasma Physics},
         year = 2026,
        month = may,
       volume = {10},
       number = {1},
          eid = {11},
        pages = {11},
          doi = {10.1007/s41614-026-00220-2},
archivePrefix = {arXiv},
       eprint = {2604.16183},
 primaryClass = {astro-ph.SR},
       adsurl = {https://ui.adsabs.harvard.edu/abs/2026RvMPP..10...11K}
}

@ARTICLE{Kar23,
       author = {{Karak}, Bidya Binay},
        title = "{Models for the long-term variations of solar activity}",
      journal = {Living Reviews in Solar Physics},
         year = 2023,
        month = dec,
       volume = {20},
       number = {1},
          eid = {3},
        pages = {3},
          doi = {10.1007/s41116-023-00037-y},
archivePrefix = {arXiv},
       eprint = {2305.17188},
 primaryClass = {astro-ph.SR},
       adsurl = {https://ui.adsabs.harvard.edu/abs/2023LRSP...20....3K}
}

@ARTICLE{KKS24,
       author = {{Kumar}, Pawan and {Karak}, Bidya Binay and {Sreedevi}, Anu},
        title = "{Variabilities in the polar field and solar cycle due to irregular properties of bipolar magnetic regions}",
      journal = {\mnras},
         year = 2024,
        month = may,
       volume = {530},
       number = {3},
        pages = {2895-2905},
          doi = {10.1093/mnras/stae1052},
archivePrefix = {arXiv},
       eprint = {2404.10526},
 primaryClass = {astro-ph.SR},
       adsurl = {https://ui.adsabs.harvard.edu/abs/2024MNRAS.530.2895K}
}

@ARTICLE{MKB17,
   author = {{Mandal}, S. and {Karak}, B.~B. and {Banerjee}, D.},
    title = "{Latitude Distribution of Sunspots: Analysis Using Sunspot Data and a Dynamo Model}",
  journal = {\apj},
archivePrefix = "arXiv",
   eprint = {1711.00222},
 primaryClass = "astro-ph.SR",
     year = 2017,
    month = dec,
   volume = 851,
      eid = {70},
    pages = {70},
      doi = {10.3847/1538-4357/aa97dc},
   adsurl = {http://adsabs.harvard.edu/abs/2017ApJ...851...70M}
}

@ARTICLE{KMB18,
       author = {{Karak}, Bidya Binay and {Mandal}, Sudip and {Banerjee}, Dipankar},
        title = "{Double Peaks of the Solar Cycle: An Explanation from a Dynamo Model}",
      journal = {\apj},
         year = 2018,
        month = oct,
       volume = {866},
       number = {1},
          eid = {17},
        pages = {17},
          doi = {10.3847/1538-4357/aada0d},
archivePrefix = {arXiv},
       eprint = {1808.03922},
 primaryClass = {astro-ph.SR},
       adsurl = {https://ui.adsabs.harvard.edu/abs/2018ApJ...866...17K}
}

@ARTICLE{KM18,
   author = {{Karak}, B.~B. and {Miesch}, M.},
    title = "{Recovery from Maunder-like Grand Minima in a Babcock--Leighton Solar Dynamo Model}",
  journal = {\apjl},
archivePrefix = "arXiv",
   eprint = {1712.10130},
 primaryClass = "astro-ph.SR",
     year = 2018,
    month = jun,
   volume = 860,
      eid = {L26},
    pages = {L26},
      doi = {10.3847/2041-8213/aaca97},
   adsurl = {http://adsabs.harvard.edu/abs/2018ApJ...860L..26K}
}

@ARTICLE{KM17,
   author = {{Karak}, B.~B. and {Miesch}, M.},
    title = "{Solar Cycle Variability Induced by Tilt Angle Scatter in a Babcock-Leighton Solar Dynamo Model}",
  journal = {\apj},
archivePrefix = "arXiv",
   eprint = {1706.08933},
 primaryClass = "astro-ph.SR",
     year = 2017,
    month = sep,
   volume = 847,
      eid = {69},
    pages = {69},
      doi = {10.3847/1538-4357/aa8636},
   adsurl = {http://adsabs.harvard.edu/abs/2017ApJ...847...69K}
}

@ARTICLE{Kar10,
   author = {{Karak}, B.~B.},
    title = "{Importance of Meridional Circulation in Flux Transport Dynamo: The Possibility of a Maunder-like Grand Minimum}",
  journal = {\apj},
archivePrefix = "arXiv",
   eprint = {1009.2479},
 primaryClass = "astro-ph.SR",
     year = 2010,
    month = dec,
   volume = 724,
    pages = {1021-1029},
      doi = {10.1088/0004-637X/724/2/1021},
   adsurl = {http://adsabs.harvard.edu/abs/2010ApJ...724.1021K}
}

@ARTICLE{Kumar22,
       author = {{Kumar}, Pawan and {Biswas}, Akash and {Karak}, Bidya Binay},
        title = "{Physical link of the polar field buildup with the Waldmeier effect broadens the scope of early solar cycle prediction: Cycle 25 is likely to be slightly stronger than Cycle 24}",
      journal = {\mnras},
         year = 2022,
        month = jun,
       volume = {513},
       number = {1},
        pages = {L112-L116},
          doi = {10.1093/mnrasl/slac043},
archivePrefix = {arXiv},
       eprint = {2203.11494},
 primaryClass = {astro-ph.SR},
       adsurl = {https://ui.adsabs.harvard.edu/abs/2022MNRAS.513L.112K}
}

@ARTICLE{Kumar21,
       author = {{Kumar}, Pawan and {Nagy}, Melinda and {Lemerle}, Alexandre and {Karak}, Bidya Binay and {Petrovay}, Kristof},
        title = "{The Polar Precursor Method for Solar Cycle Prediction: Comparison of Predictors and Their Temporal Range}",
      journal = {\apj},
         year = 2021,
        month = mar,
       volume = {909},
       number = {1},
          eid = {87},
        pages = {87},
          doi = {10.3847/1538-4357/abdbb4},
archivePrefix = {arXiv},
       eprint = {2101.05013},
 primaryClass = {astro-ph.SR},
       adsurl = {https://ui.adsabs.harvard.edu/abs/2021ApJ...909...87K}
}

@ARTICLE{Le64,
   author = {{Leighton}, R.~B.},
    title = "{Transport of Magnetic Fields on the Sun.}",
  journal = {\apj},
     year = 1964,
    month = nov,
   volume = 140,
    pages = {1547},
      doi = {10.1086/148058},
   adsurl = {http://adsabs.harvard.edu/abs/1964ApJ...140.1547L}
}

@ARTICLE{LC17,
   author = {{Lemerle}, A. and {Charbonneau}, P.},
    title = "{A Coupled 2 ${\times}$ 2D Babcock-Leighton Solar Dynamo Model. II. Reference Dynamo Solutions}",
  journal = {\apj},
archivePrefix = "arXiv",
   eprint = {1606.07375},
 primaryClass = "astro-ph.SR",
     year = 2017,
    month = jan,
   volume = 834,
      eid = {133},
    pages = {133},
      doi = {10.3847/1538-4357/834/2/133},
   adsurl = {http://adsabs.harvard.edu/abs/2017ApJ...834..133L}
}

@ARTICLE{Miesch25,
       author = {{Miesch}, Mark S.},
        title = "{Solar Cycle Prediction at NOAA's Space Weather Prediction Center}",
      journal = {Space Weather},
         year = 2025,
        month = jun,
       volume = {23},
       number = {6},
          eid = {e2025SW004444},
        pages = {e2025SW004444},
          doi = {10.1029/2025SW00444410.22541/essoar.174309656.66786487/v1},
       adsurl = {https://ui.adsabs.harvard.edu/abs/2025SpWea..2304444M}
}

@ARTICLE{mishra25,
       author = {{Mishra}, Dibya Kirti and {Jha}, Bibhuti Kumar and {Chatzistergos}, Theodosios and {Ermolli}, Ilaria and {Banerjee}, Dipankar and {Upton}, Lisa A. and {Khan}, M. Saleem},
        title = "{Ca II K Polar Network Index of the Sun: A Proxy for Historical Polar Magnetic Field}",
      journal = {\apj},
         year = 2025,
        month = apr,
       volume = {982},
       number = {2},
          eid = {78},
        pages = {78},
          doi = {10.3847/1538-4357/adb3a8},
archivePrefix = {arXiv},
       eprint = {2502.01371},
 primaryClass = {astro-ph.SR},
       adsurl = {https://ui.adsabs.harvard.edu/abs/2025ApJ...982...78M}
}

@ARTICLE{Makarov01,
       author = {{Makarov}, V.~I. and {Tlatov}, A.~G. and {Callebaut}, D.~K. and
         {Obridko}, V.~N. and {Shelting}, B.~D.},
        title = "{Large-Scale Magnetic Field and Sunspot Cycles}",
      journal = {\solphys},
         year = 2001,
        month = feb,
       volume = {198},
       number = {2},
        pages = {409-421},
          doi = {10.1023/A:1005249531228},
       adsurl = {https://ui.adsabs.harvard.edu/abs/2001SoPh..198..409M}
}

@ARTICLE{Muno13,
   author = {{Mu{\~n}oz-Jaramillo}, A. and {Dasi-Espuig}, M. and {Balmaceda}, L.~A. and 
	{DeLuca}, E.~E.},
    title = "{Solar Cycle Propagation, Memory, and Prediction: Insights from a Century of Magnetic Proxies}",
  journal = {\apjl},
archivePrefix = "arXiv",
   eprint = {1304.3151},
 primaryClass = "astro-ph.SR",
     year = 2013,
    month = apr,
   volume = 767,
      eid = {L25},
    pages = {L25},
      doi = {10.1088/2041-8205/767/2/L25},
   adsurl = {http://adsabs.harvard.edu/abs/2013ApJ...767L..25M}
}

@ARTICLE{Nagy20,
       author = {{Nagy}, Melinda and {Petrovay}, Krist{\'o}f and {Lemerle}, Alexandre and {Charbonneau}, Paul},
        title = "{Towards an algebraic method of solar cycle prediction. II. Reducing the need for detailed input data with ARDoR}",
      journal = {Journal of Space Weather and Space Climate},
         year = 2020,
        month = aug,
       volume = {10},
          eid = {46},
        pages = {46},
          doi = {10.1051/swsc/2020051},
archivePrefix = {arXiv},
       eprint = {2009.02300},
 primaryClass = {astro-ph.SR},
       adsurl = {https://ui.adsabs.harvard.edu/abs/2020JSWSC..10...46N}
}

@ARTICLE{Nagy17,
   author = {{Nagy}, M. and {Lemerle}, A. and {Labonville}, F. and {Petrovay}, K. and 
	{Charbonneau}, P.},
    title = "{The Effect of ``Rogue'' Active Regions on the Solar Cycle}",
  journal = {\solphys},
archivePrefix = "arXiv",
   eprint = {1712.02185},
 primaryClass = "astro-ph.SR",
     year = 2017,
    month = nov,
   volume = 292,
      eid = {167},
    pages = {167},
      doi = {10.1007/s11207-017-1194-0},
   adsurl = {http://adsabs.harvard.edu/abs/2017SoPh..292..167N}
}

@ARTICLE{Pal26,
       author = {{Pal}, Shaonwita},
        title = "{Which Polar Precursor Better Predicts Solar Cycles: Axial Dipole Moment or Hemispheric Polar Flux of the Sun?}",
      journal = {\apj},
         year = 2026,
        month = apr,
       volume = {1000},
       number = {2},
          eid = {189},
        pages = {189},
          doi = {10.3847/1538-4357/ae4c5a},
       adsurl = {https://ui.adsabs.harvard.edu/abs/2026ApJ..1000..189P}
}

@ARTICLE{Pet20,
       author = {{Petrovay}, Krist{\'o}f and {Nagy}, Melinda and {Yeates}, Anthony R.},
        title = "{Towards an algebraic method of solar cycle prediction. I. Calculating the ultimate dipole contributions of individual active regions}",
      journal = {Journal of Space Weather and Space Climate},
         year = 2020,
        month = aug,
       volume = {10},
          eid = {50},
        pages = {50},
          doi = {10.1051/swsc/2020050},
archivePrefix = {arXiv},
       eprint = {2009.02299},
 primaryClass = {astro-ph.SR},
       adsurl = {https://ui.adsabs.harvard.edu/abs/2020JSWSC..10...50P}
}

@ARTICLE{Petrovay20,
       author = {{Petrovay}, Krist{\'o}f},
        title = "{Solar cycle prediction}",
      journal = {Living Reviews in Solar Physics},
         year = 2020,
        month = mar,
       volume = {17},
       number = {1},
          eid = {2},
        pages = {2},
          doi = {10.1007/s41116-020-0022-z},
archivePrefix = {arXiv},
       eprint = {1907.02107},
 primaryClass = {astro-ph.SR},
       adsurl = {https://ui.adsabs.harvard.edu/abs/2020LRSP...17....2P}
}

@ARTICLE{Pesnell12,
   author = {{Pesnell}, W.~D.},
    title = "{Solar Cycle Predictions (Invited Review)}",
  journal = {\solphys},
     year = 2012,
    month = nov,
   volume = 281,
    pages = {507-532},
      doi = {10.1007/s11207-012-9997-5},
   adsurl = {http://adsabs.harvard.edu/abs/2012SoPh..281..507P}
}

@ARTICLE{Priy14,
   author = {{Priyal}, M. and {Banerjee}, D. and {Karak}, B.~B. and {Mu{\~n}oz-Jaramillo}, A. and 
	{Ravindra}, B. and {Choudhuri}, A.~R. and {Singh}, J.},
    title = "{Polar Network Index as a Magnetic Proxy for the Solar Cycle Studies}",
  journal = {\apjl},
archivePrefix = "arXiv",
   eprint = {1407.4944},
 primaryClass = "astro-ph.SR",
     year = 2014,
    month = sep,
   volume = 793,
      eid = {L4},
    pages = {L4},
      doi = {10.1088/2041-8205/793/1/L4},
   adsurl = {http://adsabs.harvard.edu/abs/2014ApJ...793L...4P}
}

@ARTICLE{qin25,
       author = {{Qin}, Lang and {Jiang}, Jie and {Wang}, Ruihui},
        title = "{Mutual Validation of Data Sets for Analyzing Tilt Angles in Solar Active Regions}",
      journal = {\apj},
         year = 2025,
        month = jun,
       volume = {986},
       number = {2},
          eid = {114},
        pages = {114},
          doi = {10.3847/1538-4357/add93a},
archivePrefix = {arXiv},
       eprint = {2502.11698},
 primaryClass = {astro-ph.SR},
       adsurl = {https://ui.adsabs.harvard.edu/abs/2025ApJ...986..114Q}
}

@ARTICLE{Sheeley05,
       author = {{Sheeley}, Jr., Neil R.},
        title = "{Surface Evolution of the Sun's Magnetic Field: A Historical Review of the Flux-Transport Mechanism}",
      journal = {Living Reviews in Solar Physics},
         year = 2005,
        month = dec,
       volume = {2},
       number = {1},
          eid = {5},
        pages = {5},
          doi = {10.12942/lrsp-2005-5},
       adsurl = {https://ui.adsabs.harvard.edu/abs/2005LRSP....2....5S}
}

@ARTICLE{Svalgaard20,
       author = {{Svalgaard}, Leif},
        title = "{Prediction of Solar Cycle 25}",
      journal = {arXiv e-prints},
         year = 2020,
        month = oct,
          eid = {arXiv:2010.02370},
        pages = {arXiv:2010.02370},
          doi = {10.48550/arXiv.2010.02370},
archivePrefix = {arXiv},
       eprint = {2010.02370},
 primaryClass = {astro-ph.SR},
       adsurl = {https://ui.adsabs.harvard.edu/abs/2020arXiv201002370S}
}

@ARTICLE{Schrijver15,
       author = {{Schrijver}, Carolus J. and {Kauristie}, Kirsti and {Aylward}, Alan D. and {Denardini}, Clezio M. and {Gibson}, Sarah E. and {Glover}, Alexi and {Gopalswamy}, Nat and {Grande}, Manuel and {Hapgood}, Mike and {Heynderickx}, Daniel and {Jakowski}, Norbert and {Kalegaev}, Vladimir V. and {Lapenta}, Giovanni and {Linker}, Jon A. and {Liu}, Siqing and {Mandrini}, Cristina H. and {Mann}, Ian R. and {Nagatsuma}, Tsutomu and {Nandy}, Dibyendu and {Obara}, Takahiro and {Paul O'Brien}, T. and {Onsager}, Terrance and {Opgenoorth}, Hermann J. and {Terkildsen}, Michael and {Valladares}, Cesar E. and {Vilmer}, Nicole},
        title = "{Understanding space weather to shield society: A global road map for 2015-2025 commissioned by COSPAR and ILWS}",
      journal = {Advances in Space Research},
         year = 2015,
        month = jun,
       volume = {55},
       number = {12},
        pages = {2745-2807},
          doi = {10.1016/j.asr.2015.03.023},
archivePrefix = {arXiv},
       eprint = {1503.06135},
 primaryClass = {physics.space-ph},
       adsurl = {https://ui.adsabs.harvard.edu/abs/2015AdSpR..55.2745S}
}

@ARTICLE{sreedevi24,
       author = {{Sreedevi}, Anu and {Jha}, Bibhuti Kumar and {Karak}, Bidya Binay and {Banerjee}, Dipankar},
        title = "{Analysis of BMR Tilt from AutoTAB Catalog: Hinting toward the Thin Flux Tube Model?}",
      journal = {\apj},
         year = 2024,
        month = may,
       volume = {966},
       number = {1},
          eid = {112},
        pages = {112},
          doi = {10.3847/1538-4357/ad34b8},
archivePrefix = {arXiv},
       eprint = {2403.09229},
 primaryClass = {astro-ph.SR},
       adsurl = {https://ui.adsabs.harvard.edu/abs/2024ApJ...966..112S}
}

@ARTICLE{Sch78,
   author = {{Schatten}, K.~H. and {Scherrer}, P.~H. and {Svalgaard}, L. and 
	{Wilcox}, J.~M.},
    title = "{Using dynamo theory to predict the sunspot number during solar cycle 21}",
  journal = {\grl},
     year = 1978,
    month = may,
   volume = 5,
    pages = {411-414},
      doi = {10.1029/GL005i005p00411},
   adsurl = {http://adsabs.harvard.edu/abs/1978GeoRL...5..411S}
}

@ARTICLE{Scott15,
   author = {{McIntosh}, S.~W. and {Leamon}, R.~J. and {Krista}, L.~D. and 
	{Title}, A.~M. and {Hudson}, H.~S. and {Riley}, P. and {Harder}, J.~W. and 
	{Kopp}, G. and {Snow}, M. and {Woods}, T.~N. and {Kasper}, J.~C. and 
	{Stevens}, M.~L. and {Ulrich}, R.~K.},
    title = "{The solar magnetic activity band interaction and instabilities that shape quasi-periodic variability}",
  journal = {Nature Communications},
     year = 2015,
    month = apr,
   volume = 6,
      eid = {6491},
    pages = {6491},
      doi = {10.1038/ncomms7491},
   adsurl = {http://adsabs.harvard.edu/abs/2015NatCo...6E6491M}
}

@ARTICLE{SK12,
   author = {{Stenflo}, J.~O. and {Kosovichev}, A.~G.},
    title = "{Bipolar Magnetic Regions on the Sun: Global Analysis of the SOHO/MDI Data Set}",
  journal = {\apj},
archivePrefix = "arXiv",
   eprint = {1112.5226},
 primaryClass = "astro-ph.SR",
     year = 2012,
    month = feb,
   volume = 745,
      eid = {129},
    pages = {129},
      doi = {10.1088/0004-637X/745/2/129},
   adsurl = {http://adsabs.harvard.edu/abs/2012ApJ...745..129S}
}

@ARTICLE{sol04,
   author = {{Solanki}, S.~K. and {Usoskin}, I.~G. and {Kromer}, B. and {Sch{\"u}ssler}, M. and 
	{Beer}, J.},
    title = "{Unusual activity of the Sun during recent decades compared to the previous 11,000 years}",
  journal = {\nat},
     year = 2004,
    month = oct,
   volume = 431,
    pages = {1084-1087},
      doi = {10.1038/nature02995},
   adsurl = {http://adsabs.harvard.edu/abs/2004Natur.431.1084S}
}

@ARTICLE{SWS08,
   author = {{Solanki}, S.~K. and {Wenzler}, T. and {Schmitt}, D.},
    title = "{Moments of the latitudinal dependence of the sunspot cycle: a new diagnostic of dynamo models}",
  journal = {\aap},
     year = 2008,
    month = may,
   volume = 483,
    pages = {623-632},
      doi = {10.1051/0004-6361:20054282},
   adsurl = {http://adsabs.harvard.edu/abs/2008A%26A...483..623S}
}

@ARTICLE{Temmer21,
       author = {{Temmer}, Manuela},
        title = "{Space weather: the solar perspective}",
      journal = {Living Reviews in Solar Physics},
         year = 2021,
        month = dec,
       volume = {18},
       number = {1},
          eid = {4},
        pages = {4},
          doi = {10.1007/s41116-021-00030-3},
archivePrefix = {arXiv},
       eprint = {2104.04261},
 primaryClass = {astro-ph.SR},
       adsurl = {https://ui.adsabs.harvard.edu/abs/2021LRSP...18....4T}
}

@ARTICLE{UH18,
       author = {{Upton}, Lisa A. and {Hathaway}, David H.},
        title = "{An Updated Solar Cycle 25 Prediction With AFT: The Modern Minimum}",
      journal = {\grl},
         year = 2018,
        month = aug,
       volume = {45},
       number = {16},
        pages = {8091-8095},
          doi = {10.1029/2018GL078387},
archivePrefix = {arXiv},
       eprint = {1808.04868},
 primaryClass = {astro-ph.SR},
       adsurl = {https://ui.adsabs.harvard.edu/abs/2018GeoRL..45.8091U}
}

@ARTICLE{UH14b,
       author = {{Upton}, Lisa and {Hathaway}, David H.},
        title = "{Effects of Meridional Flow Variations on Solar Cycles 23 and 24}",
      journal = {\apj},
         year = 2014,
        month = sep,
       volume = {792},
       number = {2},
          eid = {142},
        pages = {142},
          doi = {10.1088/0004-637X/792/2/142},
archivePrefix = {arXiv},
       eprint = {1408.0035},
 primaryClass = {astro-ph.SR},
       adsurl = {https://ui.adsabs.harvard.edu/abs/2014ApJ...792..142U}
}

@ARTICLE{VK24,
       author = {{Vashishth}, Vindya and {Karak}, Bidya Binay},
        title = "{The Role of Meridional Flow in the Generation of Solar/Stellar Magnetic Fields and Cycles}",
      journal = {\apj},
         year = 2024,
        month = oct,
       volume = {974},
       number = {1},
          eid = {6},
        pages = {6},
          doi = {10.3847/1538-4357/ad7027},
archivePrefix = {arXiv},
       eprint = {2407.16620},
 primaryClass = {astro-ph.SR},
       adsurl = {https://ui.adsabs.harvard.edu/abs/2024ApJ...974....6V}
}

@ARTICLE{McClintock+Norton+Li14,
   author = {{McClintock}, B.~H. and {Norton}, A.~A. and {Li}, J.},
    title = "{Re-examining Sunspot Tilt Angle to Include Anti-Hale Statistics}",
  journal = {\apj},
archivePrefix = "arXiv",
   eprint = {1412.5094},
 primaryClass = "astro-ph.SR",
     year = 2014,
    month = dec,
   volume = 797,
      eid = {130},
    pages = {130},
      doi = {10.1088/0004-637X/797/2/130},
   adsurl = {http://esoads.eso.org/abs/2014ApJ...797..130M}
}

@misc{Wang26,
      title={The recent anomalously weak polar field does not imply a weak field at solar cycle 25 minimum}, 
      author={Zi-Fan Wang and Jie Jiang and Yukun Luo and Ruihui Wang and Xinchun Ma and Jingxiu Wang},
      year={2026},
      eprint={2607.03178},
      archivePrefix={arXiv},
      primaryClass={astro-ph.SR},
      url={https://arxiv.org/abs/2607.03178}, 
}

@ARTICLE{Wang23,
       author = {{Wang}, Ruihui and {Jiang}, Jie and {Luo}, Yukun},
        title = "{Toward a Live Homogeneous Database of Solar Active Regions Based on SOHO/MDI and SDO/HMI Synoptic Magnetograms. I. Automatic Detection and Calibration}",
      journal = {\apjs},
         year = 2023,
        month = oct,
       volume = {268},
       number = {2},
          eid = {55},
        pages = {55},
          doi = {10.3847/1538-4365/acef1b},
archivePrefix = {arXiv},
       eprint = {2308.06914},
 primaryClass = {astro-ph.SR},
       adsurl = {https://ui.adsabs.harvard.edu/abs/2023ApJS..268...55W}
}

@ARTICLE{Wang24,
       author = {{Wang}, Ruihui and {Jiang}, Jie and {Luo}, Yukun},
        title = "{Toward a Live Homogeneous Database of Solar Active Regions Based on SOHO/MDI and SDO/HMI Synoptic Magnetograms. II. Parameters for Solar Cycle Variability}",
      journal = {\apj},
         year = 2024,
        month = aug,
       volume = {971},
       number = {1},
          eid = {110},
        pages = {110},
          doi = {10.3847/1538-4357/ad5b5f},
archivePrefix = {arXiv},
       eprint = {2405.06224},
 primaryClass = {astro-ph.SR},
       adsurl = {https://ui.adsabs.harvard.edu/abs/2024ApJ...971..110W}
}

@ARTICLE{W55,
       author = {{Waldmeier}, Max},
        title = "{Ergebnisse und Probleme der Sonnenforschung.}",
        journal = {Ergebnisse und Probleme der Sonnenforschung (Leipzig:
Geest \& Portig)},
         year = 1955,
       adsurl = {https://ui.adsabs.harvard.edu/abs/1955epds.book.....W}
}

@ARTICLE{Wang1989,
       author = {{Wang}, Y. -M. and {Nash}, A.~G. and {Sheeley}, N.~R., Jr.},
        title = "{Magnetic Flux Transport on the Sun}",
      journal = {Science},
         year = 1989,
        month = aug,
       volume = {245},
       number = {4919},
        pages = {712-718},
          doi = {10.1126/science.245.4919.712},
       adsurl = {https://ui.adsabs.harvard.edu/abs/1989Sci...245..712W}
}

@ARTICLE{WS09,
   author = {{Wang}, Y.-M. and {Sheeley}, N.~R.},
    title = "{Understanding the Geomagnetic Precursor of the Solar Cycle}",
  journal = {\apjl},
     year = 2009,
    month = mar,
   volume = 694,
    pages = {L11-L15},
      doi = {10.1088/0004-637X/694/1/L11},
   adsurl = {http://adsabs.harvard.edu/abs/2009ApJ...694L..11W}
}

@ARTICLE{Yeates20,
       author = {{Yeates}, Anthony R.},
        title = "{How Good Is the Bipolar Approximation of Active Regions for Surface Flux Transport?}",
      journal = {\solphys},
         year = 2020,
        month = sep,
       volume = {295},
       number = {9},
          eid = {119},
        pages = {119},
          doi = {10.1007/s11207-020-01688-y},
archivePrefix = {arXiv},
       eprint = {2008.03203},
 primaryClass = {astro-ph.SR},
       adsurl = {https://ui.adsabs.harvard.edu/abs/2020SoPh..295..119Y}
}

@ARTICLE{yeates23,
       author = {{Yeates}, Anthony R. and {Cheung}, Mark C.~M. and {Jiang}, Jie and {Petrovay}, Kristof and {Wang}, Yi-Ming},
        title = "{Surface Flux Transport on the Sun}",
      journal = {\ssr},
         year = 2023,
        month = jun,
       volume = {219},
       number = {4},
          eid = {31},
        pages = {31},
          doi = {10.1007/s11214-023-00978-8},
archivePrefix = {arXiv},
       eprint = {2303.01209},
 primaryClass = {astro-ph.SR},
       adsurl = {https://ui.adsabs.harvard.edu/abs/2023SSRv..219...31Y}
}

@ARTICLE{YNM08,
   author = {{Yeates}, A.~R. and {Nandy}, D. and {Mackay}, D.~H.},
    title = "{Exploring the Physical Basis of Solar Cycle Predictions: Flux Transport Dynamics and Persistence of Memory in Advection- versus Diffusion-dominated Solar Convection Zones}",
  journal = {\apj},
archivePrefix = "arXiv",
   eprint = {0709.1046},
     year = 2008,
    month = jan,
   volume = 673,
      eid = {544-556},
    pages = {544-556},
      doi = {10.1086/524352},
   adsurl = {http://adsabs.harvard.edu/abs/2008ApJ...673..544Y}
}

@ARTICLE{BN18,
       author = {{Bhowmik}, Prantika and {Nandy}, Dibyendu},
        title = "{Prediction of the strength and timing of sunspot cycle 25 reveal decadal-scale space environmental conditions}",
      journal = {Nature Communications},
         year = 2018,
        month = dec,
       volume = {9},
          eid = {5209},
        pages = {5209},
          doi = {10.1038/s41467-018-07690-0},
archivePrefix = {arXiv},
       eprint = {1909.04537},
 primaryClass = {astro-ph.SR},
       adsurl = {https://ui.adsabs.harvard.edu/abs/2018NatCo...9.5209B}
}

@ARTICLE{Petrovay+Talafha,
       author = {{Petrovay}, K. and {Talafha}, M.},
        title = "{Optimization of surface flux transport models for the solar polar magnetic field}",
      journal = {\aap},
         year = "2019",
        month = "Dec",
       volume = {632},
          eid = {A87},
        pages = {A87},
          doi = {10.1051/0004-6361/201936099},
archivePrefix = {arXiv},
       eprint = {1909.06125},
 primaryClass = {astro-ph.SR},
       adsurl = {https://ui.adsabs.harvard.edu/abs/2019A&A...632A..87P}
}

@ARTICLE{Pishkalo2010,
       author = {{Pishkalo}, M.~I.},
        title = "{Prediction of Amplitude of Solar Cycle 24 Based on Polar Magnetic Field of the Sun at Cycle Minimum}",
      journal = {Sun and Geosphere},
         year = 2010,
        month = dec,
       volume = {5},
        pages = {47-51},
       adsurl = {https://ui.adsabs.harvard.edu/abs/2010SunGe...5...47P}
}

\end{document}